\documentclass[aps,prd,10pt,twocolumn,superscriptaddress,nofootinbib,floatfix]{revtex4-2}

\usepackage{amsmath,amssymb,amsfonts,bm}
\usepackage{graphicx}
\usepackage{booktabs}
\usepackage{microtype}
\usepackage{xcolor}
\usepackage[colorlinks=true,linkcolor=blue!70!black,citecolor=blue!70!black,urlcolor=blue!70!black]{hyperref}

\newenvironment{points}{\begin{itemize}\setlength{\itemsep}{2pt}\setlength{\parsep}{0pt}\setlength{\parskip}{0pt}}{\end{itemize}}
\newcommand{\fnl}{f_{\mathrm{NL}}^{\mathrm{loc}}}
\newcommand{\kpr}{\kappa_{\mathrm{PR4}}}
\newcommand{\kcmb}{\kappa_{\mathrm{MV}}}
\newcommand{\nside}{N_{\mathrm{side}}}
\newcommand{\fsky}{f_{\mathrm{sky}}}

\newcommand{\hMpc}{\,h\,\mathrm{Mpc}^{-1}}
\newcommand{\Mpch}{\,h^{-1}\,\mathrm{Mpc}}

\begin{document}

\title{Ultra-Large-Scale Primordial Non-Gaussianity from \textit{Gaia} DR4 Galaxies, Quasars, and CMB Lensing}

\author{Ananya Mukherjee}
\email{amukherjee8@bwh.edu}
\affiliation{Brigham and Women's Hospital, Boston, Massachusetts 02115, USA}

\author{Sayantan Bhattacharya}
\email{sayantan.bhattacharya@tifr.res.in}
\affiliation{Department of Astronomy and Astrophysics, Tata Institute of Fundamental Research, Mumbai 400005, India}

\date{\today}

\begin{abstract}
The imprint of local primordial non-Gaussianity on galaxy and quasar clustering grows toward large scales, where foregrounds and variations in survey depth can mimic the signal.
We cross-correlate 1.95 million optically selected \textit{Gaia} DR4 galaxies and quasars in six redshift shells with the \textit{Planck} PR4 cosmic microwave background (CMB) lensing map over 54\% of the sky at Galactic latitudes $|b|\geq20^\circ$.
DESI and SDSS spectra calibrate the redshift distributions. Smaller-scale clustering constrains the tracer biases.
Using these cross-spectra alone and assuming a universal halo response ($p=1$), we find $\fnl=+1^{+29}_{-28}$ in the CMB convention (68\% credible interval).
For a recent-merger quasar response ($p_{\rm qso}=1.6$), we obtain $\fnl=+7^{+43}_{-41}$, and marginalizing over $1\leq p_{\rm qso}\leq1.6$ gives $\fnl=+5^{+37}_{-35}$.
In the lowest-redshift shell, quasars cluster more strongly than predicted.
\textit{Euclid} imaging reveals a sharp rise in the fraction of extended hosts, but their sky distribution does not explain the excess.
We trace much of it to stars in nearby dwarf galaxies and globular clusters.
Masking these systems or selecting astrometrically stationary sources brings the auto-power into agreement with the model at $25\leq\ell<74$.
Adding the two recovered bands at $25\leq\ell<56$ shifts the masked estimate of $\fnl$ by $0.04$ and narrows its credible interval by less than 1\%.
An exploratory analysis with angular redshift fluctuations yields $\sigma(\fnl)\simeq15$--17 at $p=1$.
\end{abstract}

\maketitle
\raggedbottom

\section{Introduction}
\label{sec:intro}

The large-scale clustering of galaxies and quasars tests whether a single slowly rolling field could have seeded the primordial density fluctuations.
Canonical single-field slow-roll inflation predicts local primordial non-Gaussianity (PNG) of order $|1-n_s|\ll1$, where $n_s$ is the scalar spectral index~\cite{Maldacena2003,CreminelliZaldarriaga2004}.
Other mechanisms, including curvaton decay and modulated reheating, can give $|\fnl|$ of order 1--100~\cite{KomatsuSpergel2001,Bartolo2004}.
We write the matter-era gravitational potential as
\begin{equation}
\Phi(\mathbf{x}) = \phi_{\mathrm{G}}(\mathbf{x}) + \fnl \left[ \phi_{\mathrm{G}}^2(\mathbf{x}) - \langle \phi_{\mathrm{G}}^2 \rangle \right],
\label{eq:local_png}
\end{equation}
where $\phi_{\rm G}(\mathbf{x})$ is the linear Gaussian primordial potential.
The \textit{Planck} cosmic microwave background (CMB) bispectrum gives $\fnl=-0.9\pm5.1$ at 68\% confidence~\cite{Planck2018PNG}.
Large-scale structure (LSS) provides a complementary test through the response of tracer abundance to long-wavelength perturbations.

A long-wavelength potential $\Phi_{\rm L}$ modulates the small-scale matter variance as $\sigma_R^2\propto1+4\fnl\Phi_{\rm L}$.
The effective bias of tracer $a$ then depends on scale~\cite{Dalal2008,MatarreseVerde2008,Slosar2008},
\begin{equation}
b_{\mathrm{eff},a}(k, z) = b_{1,a}(z) + \fnl \, b_{\phi,a}(z) \, \alpha^{-1}(k, z),
\label{eq:scale_dep_bias}
\end{equation}
where $b_{1,a}$ is the linear Eulerian bias.
We parameterize the response as $b_{\phi,a}=2\delta_c(b_{1,a}-p_a)$, with spherical-collapse threshold $\delta_c=1.686$.
The parameter $p_a$ describes how tracer selection depends on halo assembly~\cite{Slosar2008,Barreira2020,Barreira2022}.
The factor
\begin{equation}
\alpha(k, z) = \frac{2 c^2 k^2 T(k) D_{\mathrm{md}}(z)}{3 \Omega_m H_0^2}
\label{eq:alpha_poisson}
\end{equation}
relates the potential to the linear matter overdensity, where $c$ is the speed of light, $\Omega_m$ is the present-day matter density parameter, $H_0$ is the Hubble constant, and $T(k)$ is the linear matter transfer function ($T(k)\rightarrow1$ as $k\rightarrow0$).
We use the CMB convention, with $D_{\rm md}(z)\rightarrow(1+z)^{-1}$ deep in matter domination.
Since $D_{\rm md}(0)=0.7847$ and the LSS growth factor has $D(0)=1$, $f_{\rm NL}^{\rm LSS}=1.274\,\fnl$.

Beyond the matter--radiation equality scale $k_{\rm eq}\simeq0.015\hMpc$, $T(k)$ approaches unity at small $k$ and the bias correction grows as $k^{-2}$.
Much of the sensitivity therefore comes from wavelengths of $0.6$--$6\,h^{-1}{\rm Gpc}$~\cite{Slosar2008,Castorina2019,Rezaie2021eBOSS,Mueller2022eBOSS,Chaussidon2025DESI}.

On these scales, variations in survey depth, stellar crowding and extinction can also raise the tracer auto-power~\cite{Rezaie2021eBOSS,WeaverdyckHuterer2021,StoreyFisher2024Quaia,Fabbian2026QuaiaPNG}.
Cross-correlating the tracers with CMB lensing convergence $\kappa$ suppresses additive contaminants uncorrelated with $\kappa$ in the mean~\cite{SchmittfullSeljak2018,Krolewski2021unWISE,Krolewski2024DESIPNG,BermejoCliment2025DESILRG,Chiarenza2026DESIQSOxPR4,Fabbian2026QuaiaPNG}.
Residual power still increases the variance.
A covariance based only on theoretical clustering and Poisson noise can therefore overstate the precision~\cite{Knox1995,Carron2013Cov,GarciaGarcia2019NaMaster}.

Previous space-based analyses combined \textit{Gaia} DR3 candidates~\cite{GaiaDR3Extragalactic2023,Delchambre2023Apsis} with \textit{unWISE} infrared photometry~\cite{Schlafly2019unWISE} to construct \textit{Quaia}~\cite{StoreyFisher2024Quaia,Fabbian2026QuaiaPNG,BermejoCliment2026QuaiaARF}.
The 66-month baseline and updated classifiers of \textit{Gaia} DR4~\cite{GaiaDR4Summary2026} let us select both galaxies and quasars optically.

\begin{figure*}[t]
    \centering
    \includegraphics[width=0.98\textwidth]{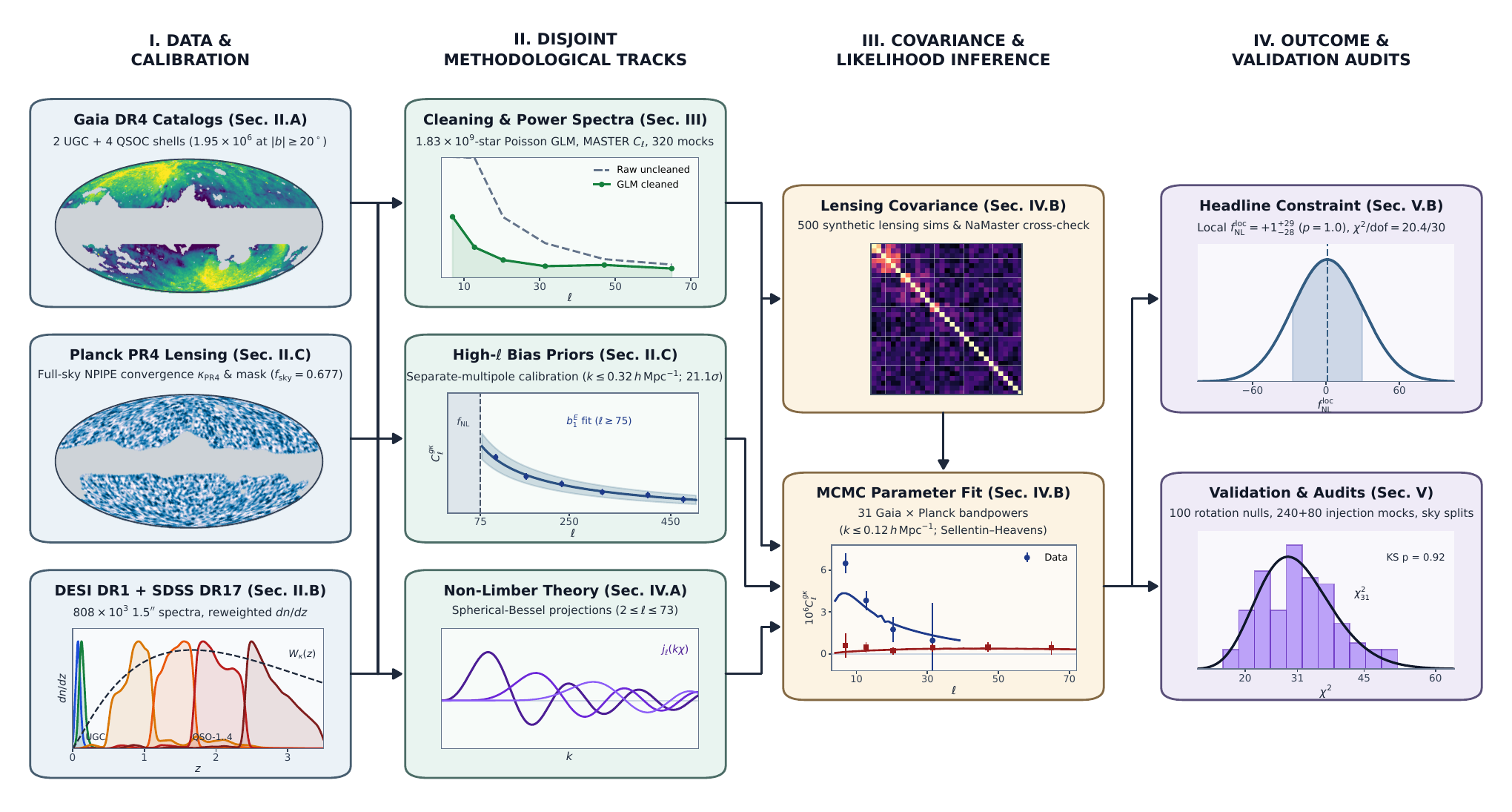}
    \caption{From the source catalogs to the $\fnl$ constraint. Columns~1--4 trace the input catalogs and spectroscopic calibration, the parallel cleaning, high-$\ell$ bias, and non-Limber tracks, the 500-simulation covariance and 31-bandpower fit, and the foreground and null audits.}
    \label{fig:pipeline_overview}
\end{figure*}

We ask two questions (Fig.~\ref{fig:pipeline_overview}).
How tightly can these tracers constrain $\fnl$ through their cross-correlations with \textit{Planck} PR4 lensing~\cite{Carron2022PR4}?
And which foregrounds limit the use of their own clustering?
Sections~\ref{sec:data}--\ref{sec:results} present the measurement and its validation.
Section~\ref{sec:discussion} compares with contemporary surveys, uses \textit{Euclid} imaging, Local Volume catalogs and \textit{Gaia} astrometry to investigate the excess power in our lowest-redshift quasar shell, and explores angular redshift fluctuations.

We adopt the flat \textit{Planck} 2018 $\Lambda$CDM cosmology~\cite{Planck2018Cosmo} with $h=0.6766$, $\Omega_b=0.04897$, $\Omega_c=0.26067$, $\Omega_m=0.30964$, $n_s=0.9665$, $\sigma_8=0.8102$ and $T_{\rm CMB}=2.7255\,{\rm K}$.

\section{Data sets and calibration}
\label{sec:data}

\subsection{\textit{Gaia} DR4 galaxy and quasar samples}
\label{subsec:samples}

Our primary sample contains two galaxy shells and four quasar shells (Table~\ref{tab:shells}).
The quasars supply most of the sensitivity to $\fnl$, while the galaxies trace nearby structure and calibrate low-redshift quasar interlopers.

We join the \textit{Gaia} DR4 \texttt{galaxy\_candidates} and \texttt{qso\_candidates} tables to \texttt{gaiadr4.gaia\_source} by \texttt{source\_id}~\cite{GaiaDR4Summary2026}.
We use Galactic coordinates $(l,b)$, broadband optical magnitude $G$ (\texttt{phot\_g\_mean\_mag}) and blue-minus-red prism color $G_{\rm BP}-G_{\rm RP}$ (\texttt{bp\_rp}).
The Discrete Source Classifier (DSC) supplies the combined class probabilities $P_{\rm gal}$ (\texttt{classprob\_dsc\_combmod\_galaxy}) and $P_{\rm qso}$ (\texttt{classprob\_dsc\_combmod\_quasar}), with $P_{\rm gal}+P_{\rm qso}\leq1$ keeping the preselected samples disjoint.

\begin{points}
\item \textit{Galaxies.} We start with 1,188,609 sources with valid $G$, an Unresolved Galaxy Classifier (UGC) redshift (\texttt{redshift\_ugc}) and $P_{\rm gal}\geq0.75$.
We require $P_{\rm gal}\geq0.80$ and $0.025\leq z_{\rm UGC}<0.280$, excluding any source in the full quasar candidate table.
This leaves 1,145,713 galaxies.
\item \textit{Quasars.} The cuts $P_{\rm qso}\geq0.80$ and template-consensus score $\texttt{zscore\_qsoc}\geq0.70$ yield 1,981,184 candidates with Quasar Classifier (QSOC) redshifts (\texttt{redshift\_qsoc}).
To limit stellar contamination and variations in depth, we raise these thresholds to 0.88 and 0.75 and require $G\leq20.65$ and $0.50\leq z_{\rm QSOC}<3.50$.
This leaves 1,370,299 quasars.
\end{points}

\begin{figure*}[t]
    \centering
    \includegraphics[width=0.95\textwidth]{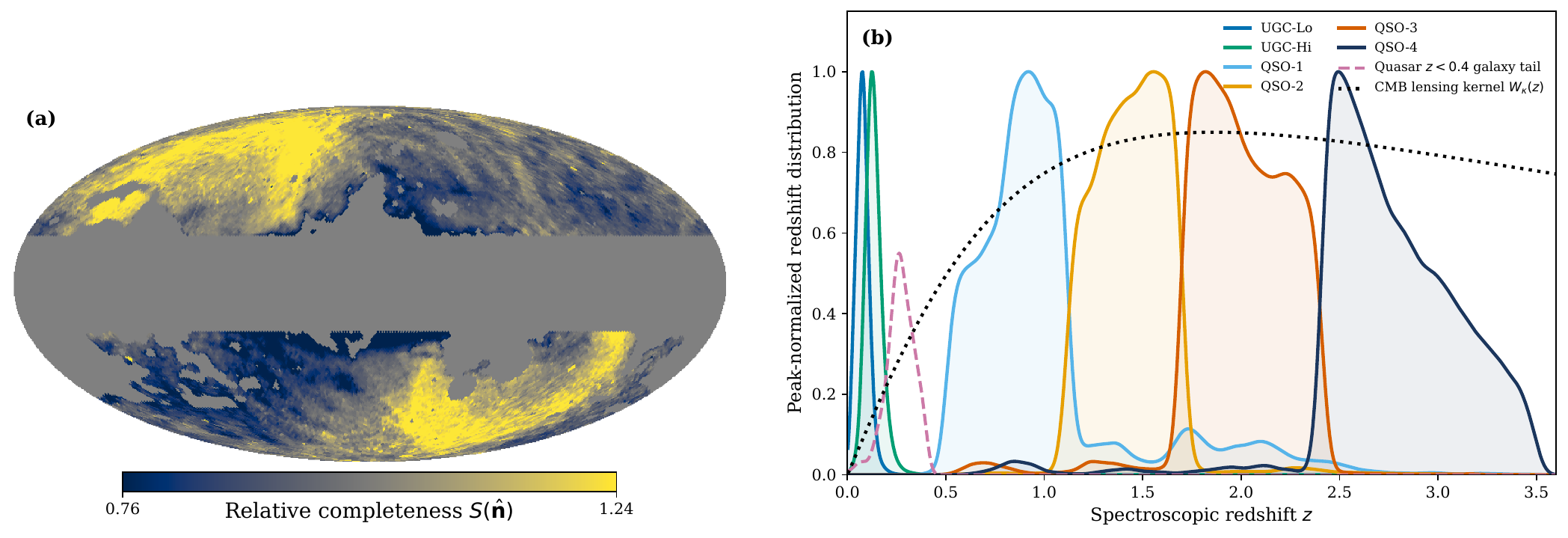}
    \caption{Sky coverage and redshift distributions. (a) Relative completeness $S(\hat{\mathbf n})$ on the primary footprint in Galactic coordinates. The arcs follow the \textit{Gaia} scanning pattern. (b) Peak-normalized spectroscopic redshift distributions for the six shells. The dashed magenta curve shows the low-redshift tail of the quasar sample. The dotted curve shows the CMB lensing kernel.}
    \label{fig:footprints_kernels}
\end{figure*}

Of the 2,516,012 selected sources, 1,946,906 lie within the primary mask and 1,672,869 within the stricter mask (Sec.~\ref{subsec:cmblensing}).
For a separate multi-tracer test~\cite{Seljak2009}, we split the three higher-redshift quasar shells by spectroscopic quality.
The label \texttt{CRF4-Hi} in Table~\ref{tab:shells} denotes sources with quality bitmask $\texttt{flags\_qsoc}=0$ and $1.50\leq z_{\rm QSOC}<3.50$.
This split uses QSOC flags alone. Section~\ref{subsec:lvdb_crf4} tests astrometric stationarity separately.

Magnification changes the counts through the factor $2.5s_{\rm mag}-1$, where $s_{\rm mag}=d\log_{10}N/dm$~\cite{Hui2007Magnification}.
We shift $G$ by $\pm0.01$ mag and recount quasars at the survey limit.
For galaxies, the 85th percentile of $G$ approximates the completeness turnover with no magnitude cut; Tables~\ref{tab:shells} and~\ref{tab:full_ablations} list and test the slopes.

\begin{table*}[t]
\caption{Properties and high-$\ell$ linear-bias priors of the \textit{Gaia} DR4 tomographic shells (Secs.~\ref{subsec:samples}--\ref{subsec:cmblensing}).}
\label{tab:shells}
\scriptsize
\begin{ruledtabular}
\begin{tabular}{lcccccccccccc}
Shell & $z_{\mathrm{Gaia}}$ & $\langle z_{\mathrm{core}} \rangle$ & $\chi(\bar{z})$ & $\ell_{\max}^{0.12}$ & $N_{\mathrm{full}}$ & $N_{\mathrm{wide}}$ & $N_{\mathrm{spec}}$ (Out.) & $100 f_{\mathrm{low}}$ & $[\ell_{\min}^{\mathrm{cal}}, \ell_{\max}^{\mathrm{cal}}]$ & $b_1^E$ Prior & $s_{\mathrm{mag}}$ & $10^5 \bar{N}_{\mathrm{shot}}$ \\
 & & & [$\Mpch$] & & & ($\fsky=0.54$) & & [$\%$] & & & & [$\mathrm{sr}$] \\
\colrule
\texttt{UGC-Lo} & $[0.025{,} 0.105)$ & $0.078$ & $230.2$ & $27.6$ & $570{,}469$ & $484{,}140$ & $208{,}935$ (0.05\%) & $0.0$ & $[25, 73]$ & $1.38 \pm 0.09$ & $0.228$ & $1.48$ \\
\texttt{UGC-Hi} & $[0.105{,} 0.280)$ & $0.134$ & $388.9$ & $46.7$ & $575{,}244$ & $450{,}942$ & $168{,}470$ (0.3\%) & $0.0$ & $[38, 123]$ & $1.37 \pm 0.08$ & $0.413$ & $1.60$ \\
\texttt{QSO-1} & $[0.500{,} 1.100)$ & $1.018$ & $2329.0$ & $279.5$ & $388{,}573$ & $277{,}263$ & $104{,}467$ (16.3\%) & $2.4 \pm 1.6$ & $[75, 505]$ & $1.75 \pm 0.14$ & $0.333$ & $2.48$ \\
\texttt{QSO-2} & $[1.100{,} 1.700)$ & $1.445$ & $2961.3$ & $355.4$ & $437{,}139$ & $324{,}511$ & $139{,}538$ (3.3\%) & $1.2 \pm 1.6$ & $[75, 505]$ & $2.11 \pm 0.13$ & $0.399$ & $2.12$ \\
\texttt{QSO-3} & $[1.700{,} 2.400)$ & $1.998$ & $3593.6$ & $431.2$ & $357{,}309$ & $270{,}882$ & $120{,}904$ (3.7\%) & $0.1 \pm 0.8$ & $[75, 505]$ & $2.84 \pm 0.19$ & $0.421$ & $2.54$ \\
\texttt{QSO-4} & $[2.400{,} 3.500)$ & $2.757$ & $4238.5$ & $508.6$ & $187{,}278$ & $139{,}168$ & $66{,}060$ (3.7\%) & $0.02 \pm 0.8$ & $[75, 505]$ & $3.90 \pm 0.40$ & $0.358$ & $4.94$ \\
\colrule
\texttt{QSOC-2-rem} & $[1.100{,} 1.700)$ & $1.418$ & $2925.4$ & $351.1$ & $374{,}781$ & $274{,}878$ & $117{,}665$ (3.9\%) & $1.2 \pm 1.6$ & $[75, 505]$ & $1.97 \pm 0.14$ & $0.466$ & $2.50$ \\
\texttt{QSOC-3-rem} & $[1.700{,} 2.400)$ & $1.977$ & $3572.9$ & $428.8$ & $292{,}777$ & $217{,}044$ & $95{,}821$ (4.5\%) & $0.1 \pm 0.8$ & $[75, 505]$ & $2.67 \pm 0.19$ & $0.514$ & $3.16$ \\
\texttt{QSOC-4-rem} & $[2.400{,} 3.500)$ & $2.732$ & $4219.9$ & $506.4$ & $127{,}010$ & $91{,}709$ & $43{,}451$ (5.6\%) & $0.02 \pm 0.8$ & $[75, 505]$ & $3.64 \pm 0.60$ & $0.528$ & $7.49$ \\
\texttt{CRF4-Hi} & $[1.500{,} 3.500)$ & $2.168$ & $3756.6$ & $450.8$ & $187{,}158$ & $150{,}930$ & $69{,}565$ (0.1\%) & $1.8 \pm 2.5$ & $[75, 505]$ & $2.95 \pm 0.31$ & $0.400$ & $4.76$ \\
\end{tabular}
\end{ruledtabular}
\par\vspace{2pt}\footnotesize\raggedright
\textit{Notes.} The upper block lists the primary shells. The lower block splits the three higher-redshift quasar shells by QSOC quality. The core means use reweighted spectra ($z_{\rm spec}\geq0.40$ for quasars). The comoving distance $\chi$ sets the ceiling $\ell_{\max}^{0.12}=0.12\hMpc\,\chi$. Counts refer to the full sky, the primary footprint and the spectroscopic matches, respectively. Parentheses give the percentage with $|\Delta z|/(1+z_{\rm spec})>0.15$. The prior on $f_{\rm low}$ combines spectroscopy and clustering. The high-$\ell$ bias fits give $\chi^2/{\rm dof}$ of $29.7/8$, $20.7/11$, $12.2/17$, $29.9/17$, $37.5/17$ and $15.7/17$ in primary-shell order. The last two columns give the count slope and the deconvolved Poisson noise.
\end{table*}

\subsection{Spectroscopic calibration of redshifts and interlopers}
\label{subsec:specz}

A nearby galaxy can contribute appreciable angular clustering even when it represents a small fraction of a quasar sample.
Its response to PNG is also weaker than that of a distant quasar.
We therefore estimate both the redshift distribution of each shell and the fraction of nearby interlopers.

We match the 3,169,793 preselected sources within $1.5''$ to spectra with zero warning flags (\texttt{zWarning}$=0$ and \texttt{ZWARN}$=0$ across $1.56\times10^7$ spectra) in SDSS DR17~\cite{Abdurrouf2022SDSSDR17} and DESI DR1~\cite{DESIDR1_2025}.
About 808,000 matches fall in the six primary shells.
Shifting declinations by $+1'$ gives chance-match rates of 0.06--0.11\%.
To account for spectroscopic targeting, we reweight each shell's matches on a quantile grid in $G$ and $G_{\rm BP}-G_{\rm RP}$ before estimating $dn_a/dz$ [Fig.~\ref{fig:footprints_kernels}(b)].

We measure the core scatter with $\sigma_{\rm NMAD}=1.4826\,{\rm median}(|\Delta z|/(1+z_{\rm spec}))$, where $\Delta z=z_{\rm Gaia}-z_{\rm spec}$.
It ranges from 0.020 to 0.025 for galaxies and from 0.004 to 0.008 for quasars.
The narrow quasar cores conceal two distinct sources of error.

\begin{points}
\item \textit{Line confusion.} A misidentified emission line can move a quasar between shells.
We split the range $0.4\leq z_{\rm spec}<4.2$ at 1.1, 1.7 and 2.4.
The fraction in the intended interval is 0.80 in \texttt{QSO-1} and 0.94--0.96 in the higher-redshift shells.
Each fraction $\alpha_{a,c}$ carries the bias and PNG response of its true interval $c$ [Eq.~(\ref{eq:exact_operator_decomp})].
\item \textit{Nearby galaxies.} Below $z_{\rm spec}=0.40$ the reweighted fraction is 1.25\% in \texttt{QSO-1} and 0.02--0.15\% in the other quasar shells.
We check these fractions using cross-correlations with \texttt{UGC-Hi} at $16\leq\ell<25$~\cite{Newman2008,Menard2013}.
\end{points}

The clustering estimate exceeds the spectroscopic overlap by about one percentage point in \texttt{QSO-1}, \texttt{QSO-2} and \texttt{CRF4-Hi}.
Shared selection effects may account for the difference.
We combine the estimates into broad Gaussian priors on $f_{\rm low}$ (Table~\ref{tab:shells}) and reserve $25\leq\ell<38$ for validation.
Using spectroscopy alone shifts $\fnl$ by $+4$ (Table~\ref{tab:full_ablations}).

\subsection{CMB lensing maps, masks and high-\texorpdfstring{$\ell$}{ell} bias priors}
\label{subsec:cmblensing}

\textit{Lensing map.}
We use the minimum-variance \textit{Planck} PR4 convergence map $\kpr$~\cite{Carron2022PR4} at $\nside=256$, averaging to $\nside=64$ for the large-scale fit.
We also combine PR4 with ACT DR6~\cite{Madhavacheril2024ACT,Qu2024ACT} by inverse-noise weighting over their common sky ($\fsky=0.208$).
We use this combination only as a check because the reconstructions can share noise.

We adopt the PR4 full-sky response because the paired simulations needed to recalibrate it on our footprint have restricted access.
Related analyses find corrections of a few percent at low multipoles~\cite{Krolewski2024DESIPNG,Chiarenza2026DESIQSOxPR4}.
Calibrating the tracer biases against the same lensing map partly absorbs this uncertainty.

\textit{Bias calibration.}
To separate linear bias from the $k^{-2}$ PNG signal, we calibrate each shell on smaller angular scales disjoint from its $\fnl$ fit.
Table~\ref{tab:shells} lists the ranges and priors.
We cap the calibration at $\min(\lfloor0.32\hMpc\,\chi(\bar z_a)-1/2\rfloor,505)$.

At $\nside=256$ we fit a one-loop bias model to the tracer auto-spectrum $C_\ell^{gg}$, the lensing cross-spectrum $C_\ell^{g\kappa}$ and the quadratic skew-spectrum $C_\ell^{g^2\kappa}$~\cite{Desjacques2018Bias,MunshiHeavens2010,Schmittfull2015Skew}.
The skew-spectrum correlates $\kpr$ with the squared, $20'$-smoothed tracer overdensity after Poisson subtraction.
We combine a 24-region jackknife with a Gaussian covariance and marginalize over quadratic Lagrangian bias $b_2^L$, tidal bias $b_{s^2}^L$ and shot-noise stochasticity $\alpha_{\rm shot}$ to obtain the Eulerian ($E$) linear bias $b_{1,a}^{E}=1+b_{1,a}^{L}$ from its Lagrangian ($L$) value.
The one-loop approximation is least secure near the low-redshift edge of \texttt{UGC-Lo}, which carries little weight in the $\fnl$ fit (Sec.~\ref{subsec:auto_audit}).

\textit{Sky coverage.}
We intersect the PR4 mask with Galactic latitude $|b|\geq20^\circ$ and $2^\circ$-smoothed stellar color excess $E(G_{\rm BP}-G_{\rm RP})\leq0.20$.
We exclude circles of radii $9^\circ$, $6^\circ$ and $3.5^\circ$ around the Large and Small Magellanic Clouds and M31, respectively.
We taper the binary mask $B$ using $W(\hat{\mathbf n})=B\,{\rm clip}(2B_{\rm sm}-1,0,1)$, where $B_{\rm sm}$ is smoothed with a $3^\circ$ FWHM Gaussian.

The active footprint ($W>0.05$) covers $\fsky^{\rm active}=0.542$ (54.2\% of the sky), with effective mode-counting fraction $\fsky^{\rm eff}=\langle W^2\rangle^2/\langle W^4\rangle=0.506$ (0.452 and 0.419 for $|b|\geq25^\circ$ and color excess $\leq0.18$).

\section{From source counts to angular power spectra}
\label{sec:systematics}

\begin{table}[t]
\caption{Signal retained after cleaning and null cross-spectra from rotated lensing maps (Secs.~\ref{subsec:master_transfer} and~\ref{subsec:null_tests}).}
\label{tab:transfer}
\begin{ruledtabular}
\begin{tabular}{ccccc}
$[\ell_{\min}, \ell_{\max})$ & $\ell_{\mathrm{eff}}$ & $T_b^{\mathrm{cross}}$ & $T_b^{\mathrm{auto}}$ & $10^6\langle C_b^{a\kappa_{\mathrm{rot}}} \rangle$ \\
\colrule
$[4, 10)$ & $6.92$ & $0.759 \pm 0.014$ & $0.096 \pm 0.043$ & $-0.08 \pm 0.63$ \\
$[10, 16)$ & $12.72$ & $0.923 \pm 0.013$ & $0.585 \pm 0.042$ & $+0.02 \pm 0.32$ \\
$[16, 25)$ & $20.33$ & $0.950 \pm 0.010$ & $0.789 \pm 0.035$ & $+0.01 \pm 0.15$ \\
$[25, 38)$ & $31.44$ & $0.995 \pm 0.007$ & $0.976 \pm 0.027$ & $-0.00 \pm 0.09$ \\
$[38, 56)$ & $47.07$ & $0.997 \pm 0.004$ & $0.989 \pm 0.019$ & $+0.01 \pm 0.07$ \\
$[56, 74)$ & $64.91$ & $1.000 \pm 0.005$ & $1.004 \pm 0.018$ & $-0.01 \pm 0.05$ \\
\end{tabular}
\end{ruledtabular}
\par\vspace{2pt}\footnotesize\raggedright
\textit{Notes.} The effective multipole uses weights $2\ell+1$. Transfer errors are standard errors of the mean over 320 mocks. The last column gives the inverse-variance-weighted mean cross-power and the scatter of individual rotations across 100 lensing rotations.
\end{table}

\subsection{Selection function and completeness}
\label{subsec:templates}

The \textit{Gaia} scanning pattern and the Milky Way leave distinct signatures in the source counts.
Near ecliptic latitudes $|\beta|\simeq45^\circ$, more frequent transits improve classification and redshift completeness near the faint limit [Fig.~\ref{fig:footprints_kernels}(a)].
At low Galactic latitudes, crowded fields blend transits and dust dims background sources.

Noisy templates can leave residual structure after cleaning~\cite{Elsner2016ModeProjection,WeaverdyckHuterer2021}.
We build seven \texttt{HEALPix} maps at $\nside=64$ from all $1.83\times10^9$ sources with $G<21$~\cite{Gorski2005HEALPix}.
They trace total and faint ($19<G<21$) star counts, color excess, astrometric Renormalized Unit Weight Error (\texttt{ruwe}), blended-transit fraction (\texttt{ipd\_frac\_multi\_peak}), transit counts (\texttt{mean\_g\_nobs}) and visibility periods (\texttt{mean\_vis\_periods}).
The median pixel contains about 3,900 stars, so we use the maps without spatial smoothing.

We fit each shell's relative completeness $S_a(\hat{\mathbf n})=\exp(\gamma_{0,a}+\mathbf X_{\rm sys}\bm\gamma_a)$, with intercept $\gamma_{0,a}$ and coefficients $\bm\gamma_a$, using a regularized Poisson generalized linear model (GLM)~\cite{WeaverdyckHuterer2021}.
Appendix~\ref{app:methods} specifies the templates and their interactions.
For pixel $p$ we estimate the weighted mean count per pixel and overdensity as
\[
 \bar N_a=\frac{\sum_p W_p N_{a,p}}{\sum_p W_p S_{a,p}},
 \qquad \delta_{a,p}=\frac{N_{a,p}}{\bar N_a S_{a,p}}-1 .
\]
The model accounts for $R_{\rm sys}^2=16$--23\% of the pixel-count variance in galaxies and 6--12\% in quasars.

\begin{figure*}[t]
    \centering
    \includegraphics[width=0.95\textwidth]{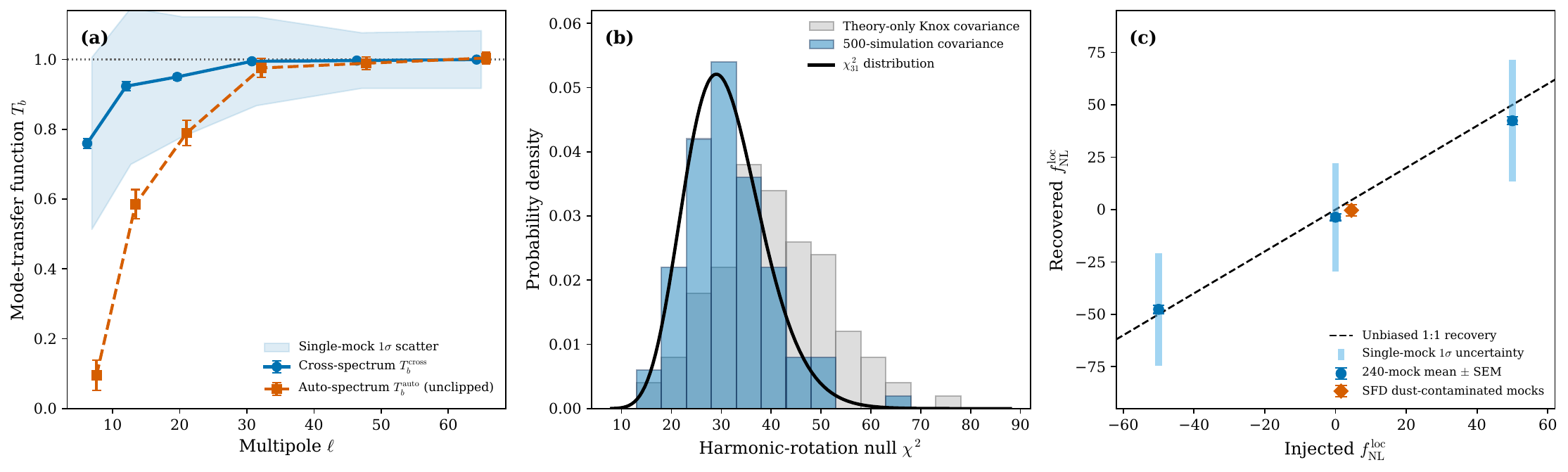}
    \caption{Three checks on the measurement. (a) Signal retained after completeness fitting in 320 \texttt{QSO-2} mocks. The lowest band retains much more cross-power than auto-power. (b) Null $\chi^2$ for 100 rotations of the lensing field. The simulation covariance (blue) follows the expected $\chi^2_{31}$ distribution more closely than the fixed-theory covariance (gray). (c) Mean posterior medians for 240 mocks per input (blue) and 80 dust-modulated mocks at zero input (diamond, offset for clarity). The bars distinguish single-sky uncertainty from uncertainty on the mean. Recovery falls below the input at $+50$ (Sec.~\ref{subsec:null_tests}).}
    \label{fig:systematics_transfer}
\end{figure*}

\subsection{Power spectra and signal loss}
\label{subsec:master_transfer}

We estimate the pseudo-spectra $\tilde C_\ell^{ij}$ of the masked maps up to $\ell=95$ using \texttt{MASTER}~\cite{Hivon2002MASTER,Alonso2019NaMaster}.
For each tracer auto-spectrum we subtract the spatially varying pseudo-spectrum Poisson contribution (corresponding to deconvolved shot noise $\bar N_{\rm shot}$ in Table~\ref{tab:shells}),
\begin{equation}
\tilde{N}_{\mathrm{shot}}^{(i)} = \frac{\Omega_{\mathrm{pix}}}{N_{\mathrm{pix}}} \sum_{p \in \mathrm{active}} \frac{W_p^2}{\bar{N}_i \, S_i(\hat{\mathbf{n}}_p)},
\label{eq:shot_noise}
\end{equation}
where $N_{\rm pix}=12\nside^2$ is the total pixel count and $\Omega_{\rm pix}=4\pi/N_{\rm pix}$ is the pixel solid angle.
We correct for the mixing of modes by the mask using the spin-0 coupling matrix $M_{\ell\ell'}(W)$ over $2\leq\ell\leq73$~\cite{Hivon2002MASTER}.
Table~\ref{tab:transfer} lists the six multipole bands indexed by $b$.

Let $P$ average multipoles in each band $b$ with weights $2\ell+1$, and let $Q$ assign a constant bandpower to its multipoles.
With $K=PMQ$, we apply the same binning and mask correction to the data and the theory,
\[
 \hat{\mathbf C}=D\tilde{\mathbf C},\qquad
 D_{b\ell}=\frac{(K^{-1}P)_{b\ell}}{T_b},\qquad
 \mathcal F=K^{-1}PM .
\]
Here $D_{b\ell}$ is the binned deconvolution operator, $\mathcal F_{b\ell}$ is the bandpower window matrix and $T_b$ corrects the data for signal lost in the completeness fit.

We measure $T_b$ by refitting the GLM on 320 contaminated Poisson realizations of \texttt{QSO-2}~\cite{Elsner2016ModeProjection,WeaverdyckHuterer2021}.
For each mock, we compare the GLM-cleaned ($\rm cln$) and uncontaminated input ($\rm true$) maps by averaging $T_b^{\rm cross}=\langle\hat C_b^{\rm cln,true}/\hat C_b^{\rm true,true}\rangle$ and $T_b^{\rm auto}=\langle(\hat C_b^{\rm cln,cln}-\bar N_{\rm shot})/\hat C_b^{\rm true,true}\rangle$.

The difference matters most at $4\leq\ell<10$ [Fig.~\ref{fig:systematics_transfer}(a)].
Cleaning retains $76\%$ of the cross-power ($T_0^{\rm cross}=0.759\pm0.014$) but only $10\%$ of the auto-power ($T_0^{\rm auto}=0.096\pm0.043$).
We exclude this band from every auto-spectrum fit.
The floor $T_b^{\rm auto}=0.45$ applies only to diagnostic plots and the excess-power mock inputs.
The primary fit uses $T_b^{\rm cross}$ alone. Recalibrating the transfer at the observed footprint density shifts $\fnl$ by $-0.11$.

\begin{figure*}[t]
    \centering
    \includegraphics[width=0.98\textwidth]{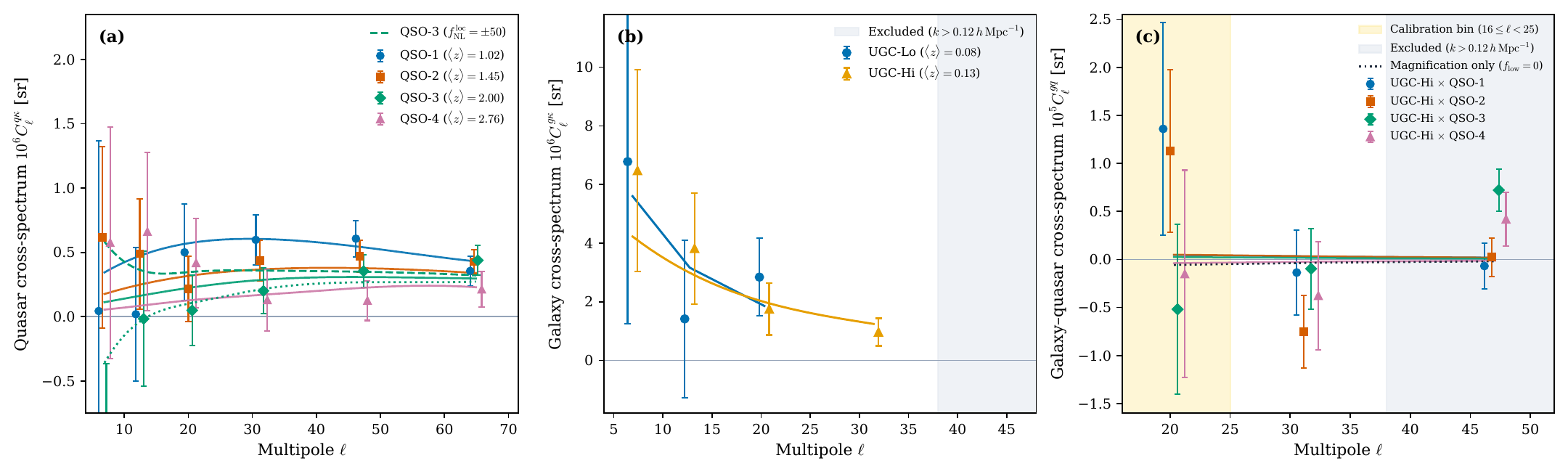}
    \caption{Cross-spectra of (a) quasars and (b) galaxies with \textit{Planck} PR4 lensing. Solid curves show the $\fnl=0$ model calibrated at high $\ell$. Green dashed and dotted curves show $\fnl=\pm50$ for \texttt{QSO-3}. (c) Cross-correlations with \texttt{UGC-Hi} test the low-redshift tail of each quasar shell. The held-out band at $25\leq\ell<38$ agrees with the model. The \texttt{QSO-3} excess near $\ell=47$ lies beyond the adopted scale cut.}
    \label{fig:spectra_interloper}
\end{figure*}

\section{Model and likelihood}
\label{sec:theory}

\subsection{Angular spectra beyond the Limber approximation}
\label{subsec:nonlimber}

At $\ell\lesssim30$, the Limber approximation loses accuracy for redshift-space distortions (RSD) and magnification~\cite{Padmanabhan2007,LoVerdeAfshordi2008,Fang2020NonLimber}.
We integrate the spherical Bessel functions at each multipole from 2 to 75.
Keeping separate terms for density, RSD, PNG and magnification lets us vary the tracer bias without rescaling the bias-independent terms~\cite{Kaiser1987,Padmanabhan2007,Hui2007Magnification}.
The radial transfer function is
\begin{align}
\mathcal{I}_\ell^{(a)}(k) &= (1 - f_{\mathrm{low},a}) \sum_{c=1}^{4} \alpha_{a,c} \Big[ b_{1,(a,c)} \mathcal{J}_{\ell,\delta}^{(a,c)}(k) \nonumber \\
&\quad + \mathcal{J}_{\ell,\mathrm{RSD}}^{(a,c)}(k) + \fnl (b_{1,(a,c)} - p_a) \mathcal{J}_{\ell,\phi}^{(a,c)}(k) \Big] \nonumber \\
&\quad + f_{\mathrm{low},a} \Big[ b_{\mathrm{low}} \mathcal{J}_{\ell,\delta}^{(a,\mathrm{low})}(k) + \mathcal{J}_{\ell,\mathrm{RSD}}^{(a,\mathrm{low})}(k) \Big] \nonumber \\
&\quad + (2.5 s_{\mathrm{mag},a} - 1) \mathcal{J}_{\ell,\mu}^{(a)}(k).
\label{eq:exact_operator_decomp}
\end{align}
Each quasar shell combines four true-redshift intervals with weights $\alpha_{a,c}$ (Sec.~\ref{subsec:specz}).
We use $b_{1,a}$ in the primary interval and $b_{1,c}$ for objects assigned to the wrong interval.
For galaxies, $\alpha_{a,c}=\delta_{c,1}$ and $f_{\rm low,a}=0$.
We fix the low-redshift interloper bias to $b_{\rm low}=1.37$. Omitting the PNG response of this small component changes $\fnl$ by less than 0.2.

For comoving radial distance $\chi$ and Hubble expansion rate $H(z)$, define $W_{g,a}^X=(H/c)\,dn_a^X/dz$ for $X\in\{c,{\rm low},{\rm tot}\}$.
The radial integrals are
\begin{align}
\mathcal{J}_{\ell,\delta}^{(a,X)}(k) &= \int_0^{\chi_{\max}} d\chi \, W_{g,a}^{X}(\chi) D(\chi) j_\ell(k\chi), \label{eq:op_delta} \\
\mathcal{J}_{\ell,\mathrm{RSD}}^{(a,X)}(k) &= -\int_0^{\chi_{\max}} d\chi \, W_{g,a}^{X}(\chi) f(\chi) D(\chi) j_\ell''(k\chi), \label{eq:op_rsd} \\
\mathcal{J}_{\ell,\phi}^{(a,c)}(k) &= \frac{3\delta_c \Omega_m H_0^2}{c^2 k^2 \tilde{T}(k)} \nonumber \\
&\quad \times \int_0^{\chi_{\max}} d\chi \, W_{g,a}^{c}(\chi) \frac{D(\chi)}{D_{\mathrm{md}}(\chi)} j_\ell(k\chi), \label{eq:op_phi} \\
\mathcal{J}_{\ell,\mu}^{(a)}(k) &= \frac{3\Omega_m H_0^2}{c^2} \int_0^{\chi_{\max}} d\chi \, (1+z)\chi D(\chi) j_\ell(k\chi) \nonumber \\
&\quad \times \int_\chi^{\chi_{\max}} d\chi' \, W_{g,a}^{\mathrm{tot}}(\chi') \left(1 - \frac{\chi}{\chi'}\right), \label{eq:op_mu}
\end{align}
paired with the convergence kernel for CMB photons from $\chi_\star=\chi(1090)$. In the baseline calculation we integrate to $\chi_{25}=\chi(25)$,
\begin{align}
\mathcal{I}_\ell^{(\kappa)}(k) &= \frac{\sqrt{\ell(\ell+1)}}{\ell + 1/2} \, \frac{3\Omega_m H_0^2}{2c^2} \nonumber \\
&\quad \times \int_0^{\chi_{25}} d\chi \, (1+z)\chi \left(1 - \frac{\chi}{\chi_\star}\right) D(\chi) j_\ell(k\chi),
\label{eq:cmb_kernel}
\end{align}
where the prefactor approximates the angular Laplacian~\cite{LoVerdeAfshordi2008}.
We use linear growth factor $D(\chi)$ normalized to $D(0)=1$, $D_{\rm md}=0.7847\,D$, logarithmic growth rate $f(\chi)=d\ln D/d\ln a$, spherical Bessel function $j_\ell(x)$ (with primes denoting derivatives with respect to $x$), and the Eisenstein--Hu transfer function $\tilde T(k)=T(k)/T(0)$~\cite{EisensteinHu1998}.

We checked the projection by moving $\ell(\ell+1)/(k\chi)^2$ inside both lensing integrals, dropping the external prefactor and integrating to $\chi_\star$; under identical numerical marginalization, the median shifts by $+0.46$ and $\sigma(\fnl)$ changes from $29.35$ to $29.18$.

Both maps carry the $\nside=64$ \texttt{HEALPix} pixel window $p_{64}(\ell)$~\cite{Gorski2005HEALPix}.
Using only one power of the window would shift $\fnl$ by $-2.7$.
We include both when precomputing the integrals over the present-day linear matter power spectrum $P_{\rm lin}(k,0)$,
\begin{align}
\mathcal{M}_{b,\alpha\beta} &= \sum_{\ell=2}^{73} \mathcal{F}_{b\ell} \, \frac{2}{\pi} p_{64}^2(\ell) \nonumber \\
&\quad \times \int_0^\infty dk \, k^2 P_{\mathrm{lin}}(k, 0) \mathcal{J}_{\ell,\alpha}(k) \mathcal{J}_{\ell,\beta}(k).
\label{eq:op_tensor}
\end{align}
At each Markov chain Monte Carlo (MCMC) step we combine these integrals using the coefficients $\mathbf v(\theta)$ of Eq.~(\ref{eq:exact_operator_decomp}),
$\mathbf C_b^{\rm th}(\theta)=\mathbf v(\theta)\mathcal M_b\mathbf v(\theta)^{\mathsf T}$.

Our fiducial halo response has $p_{\rm gal}=p_{\rm qso}=1$~\cite{Slosar2008,Barreira2020,Barreira2022,Chaussidon2025DESI}.
We also test $p_{\rm gal}=0.55$, $p_{\rm qso}=1.3$ or 1.6, and a uniform prior on $p_{\rm qso}$ between 1 and 1.6.

\begin{table}[t]
\caption{Agreement of each set of spectra with the $\fnl=0$ model (Sec.~\ref{subsec:auto_audit}).}
\label{tab:block_chi2}
{\footnotesize
\begin{ruledtabular}
\begin{tabular}{lccc}
Data-Vector Block ($k \le 0.12\hMpc$) & $N_{\mathrm{bp}}$ & $\chi^2$ & $p$-val \\
\colrule
All 6 shells $\times\kpr$ ($4 \le \ell < 74$) & $31$ & $20.85$ & $0.916$ \\
\quad \texttt{UGC-Lo,Hi} $\times\kpr$ & $7$ & $3.09$ & $0.877$ \\
\quad \texttt{QSO-1..4} $\times\kpr$ & $24$ & $16.38$ & $0.874$ \\
\colrule
\texttt{UGC-Hi} auto ($16 \le \ell < 38$) & $2$ & $0.51$ & $0.776$ \\
\texttt{UGC-Hi}$\times$\texttt{QSO-1,2} ($25 \le \ell < 38$) & $2$ & $4.59$ & $0.101$ \\
\texttt{UGC-Hi}$\times$\texttt{QSO-3,4} ($25 \le \ell < 38$) & $2$ & $0.50$ & $0.778$ \\
\colrule
\texttt{QSO-2..4} auto \& cross ($16 \le \ell < 56$) & $18$ & $25.37$ & $0.115$ \\
\texttt{QSO-1} auto \& $\times$\texttt{QSO} ($16 \le \ell < 56$) & $12$ & $104.95$ & $<10^{-15}$ \\
\end{tabular}
\end{ruledtabular}
}
\par\vspace{2pt}\footnotesize\raggedright
\textit{Notes.} We fix $\fnl=0$ and the biases at their prior means. Lensing blocks use the Hartlap-corrected simulation covariance. Internal spectra use a Gaussian Knox covariance with statistical errors alone. The galaxy-tail validation uses only $25\leq\ell<38$.
\end{table}

\begin{figure*}[t]
    \centering
    \includegraphics[width=0.95\textwidth]{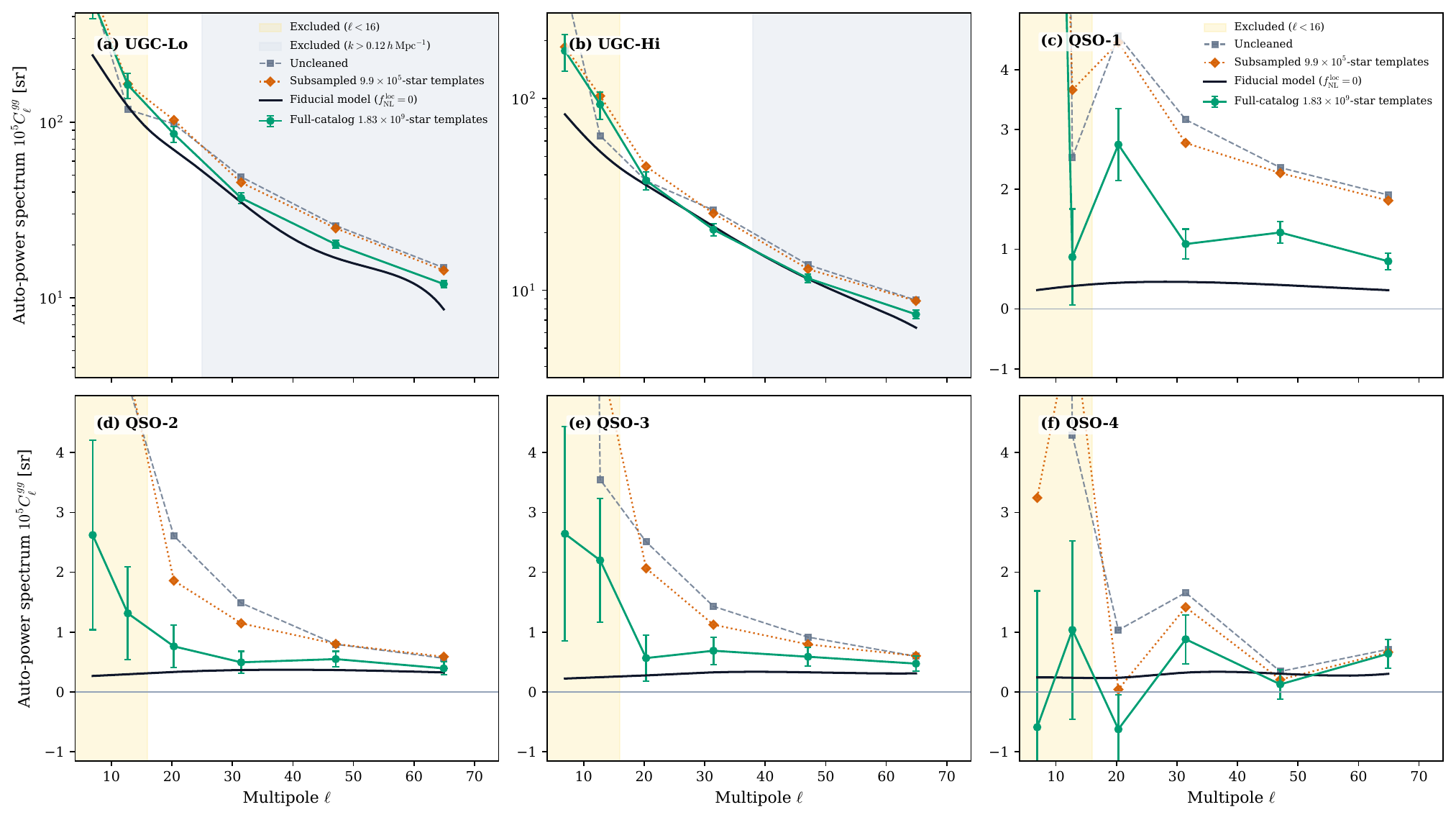}
    \caption{Shot-noise-subtracted auto-spectra before cleaning (gray squares), after fitting templates from a stellar subsample (orange diamonds) and after fitting full-catalog templates (green circles). Black curves show the $\fnl=0$ prediction. Over $16\leq\ell<56$, the higher-redshift quasar shells (d--f) agree with the model after cleaning. Excess power persists in \texttt{QSO-1} (c). The excluded lowest band uses the display floor described in Sec.~\ref{subsec:master_transfer}.}
    \label{fig:all_autospectra}
\end{figure*}

\subsection{Covariance and parameter inference}
\label{subsec:likelihood}

The primary data vector contains 31 tracer--lensing bandpowers.
We keep bands with $4\leq\ell<74$ and $\ell_{{\rm eff},b}\leq0.12\hMpc\,\chi(\bar z_a)$ (Table~\ref{tab:shells}).
This leaves three bands for \texttt{UGC-Lo}, four for \texttt{UGC-Hi} and six for each quasar shell.
We examine internal tracer spectra separately over $16\leq\ell<56$.

The lowest band is especially sensitive to PNG and requires the largest transfer correction.
It also extends below the $L=8$ threshold used in \textit{Planck} cosmological lensing analyses.
We therefore repeat the fit with $\ell\geq10$ (Table~\ref{tab:headline_fnl}).

We hold the cleaned \textit{Gaia} maps fixed and cross-correlate them with 500 Gaussian lensing skies drawn from the measured PR4 signal-plus-noise spectrum.
This procedure preserves the measured tracer power and the overlap between shells.
End-to-end PR4/\texttt{NPIPE} simulation pairs have restricted access; Gaussian lensing skies suffice for $C_\ell^{a\kappa}$ because $\kpr$ is noise-dominated across most multipoles while holding the cleaned \textit{Gaia} maps fixed retains the dominant tracer excess variance.
We apply the same mask, mode-coupling correction and transfer to each realization, then add the correlated-signal term in Eq.~(\ref{eq:mc500_cov}).
An analytic \texttt{NaMaster} covariance computed from smoothed measured pseudo-spectra~\cite{GarciaGarcia2019NaMaster} agrees to within 2.2\% in the median bandpower error.

We fit $\fnl$, six linear biases and four interloper fractions with \texttt{emcee}~\cite{ForemanMackey2013emcee}.
We use the Sellentin--Heavens Student-$t$ likelihood~\cite{SellentinHeavens2016} [Eq.~(\ref{eq:sellentin_heavens})], a uniform prior $-260<\fnl<260$ and the Gaussian priors in Table~\ref{tab:shells}.

\begin{table*}[t]
\caption{Constraints on $\fnl$ from \textit{Gaia} DR4 and \textit{Planck} PR4 in the CMB convention (Sec.~\ref{subsec:auto_audit}).}
\label{tab:headline_fnl}
\footnotesize
\begin{ruledtabular}
\begin{tabular}{llcccccc}
Configuration & $(p_{\mathrm{gal}}, p_{\mathrm{qso}})$ & $\fnl$ ($68\%$ C.I.) & $\sigma(\fnl)$ & $95\%$ C.I. & $N_{\mathrm{data}}$ & $\chi^2/\mathrm{dof}$ & $p$-val \\
\colrule
\textbf{6-shell $\times\kpr$ ($|b|\ge 20^\circ$, $\ell\ge 4$, 500-sim cov.)} & $(1.0, 1.0)$ & $+1^{+29}_{-28}$ & $29$ & $[-56, +59]$ & $31$ & $20.4/30$ & $0.904$ \\
\textbf{6-shell $\times\kpr$ ($|b|\ge 20^\circ$, $\ell\ge 4$, 500-sim cov.)} & $(1.0, 1.3)$ & $+4 \pm 35$ & $35$ & $[-66, +74]$ & $31$ & $20.4/30$ & $0.906$ \\
\textbf{6-shell $\times\kpr$ ($|b|\ge 20^\circ$, $\ell\ge 4$, 500-sim cov.)} & $(1.0, 1.6)$ & $+7^{+43}_{-41}$ & $42$ & $[-77, +94]$ & $31$ & $20.4/30$ & $0.906$ \\
\textbf{6-shell $\times\kpr$ ($|b|\ge 20^\circ$, $\ell\ge 4$, 500-sim cov.)} & $p_{\mathrm{qso}}\sim\mathcal{U}[1,1.6]$ & $+5^{+37}_{-35}$ & $36$ & $[-65, +80]$ & $31$ & $20.4/30$ & $0.906$ \\
\textbf{Analytic mode-coupled covariance cross-check} & $(1.0, 1.0)$ & $+3 \pm 30$ & $30$ & $[-56, +63]$ & $31$ & $18.6/30$ & $0.948$ \\
Conservative multipole cut ($\ell\ge 10$, 500-sim cov.) & $(1.0, 1.0)$ & $+6^{+37}_{-33}$ & $35$ & $[-61, +81]$ & $25$ & $12.5/24$ & $0.974$ \\
\colrule
Strict mask 6-shell $\times\kpr$ ($|b|\ge 25^\circ$) & $(1.0, 1.0)$ & $+8^{+34}_{-33}$ & $34$ & $[-57, +75]$ & $31$ & $29.3/30$ & $0.501$ \\
4 quasar shells only $\times\kpr$ ($0.5\le z < 3.5$) & $p_{\mathrm{qso}} = 1.0$ & $0^{+31}_{-29}$ & $30$ & $[-56, +62]$ & $24$ & $16.0/23$ & $0.856$ \\
2 galaxy shells only $\times\kpr$ ($0.025\le z < 0.28$) & $p_{\mathrm{gal}} = 1.0$ & $+10^{+173}_{-183}$ & $178$ & $[-247, +248]$ & $7$ & $3.1/6$ & $0.799$ \\
Unsplit $z\ge 1.1$ quasars $\times\kpr$ (\texttt{QSO-2..4}) & $p_{\mathrm{qso}} = 1.0$ & $-3^{+30}_{-31}$ & $30$ & $[-62, +58]$ & $18$ & $13.4/17$ & $0.710$ \\
Split $z\ge 1.1$ quasars $\times\kpr$ (\texttt{CRF4}$+$\texttt{rem}) & $p_{\mathrm{qso}} = 1.0$ & $-10^{+36}_{-35}$ & $36$ & $[-82, +63]$ & $24$ & $16.3/23$ & $0.840$ \\
Quasars shared with \textit{Quaia} DR3 $\times\kpr$ & $p_{\mathrm{qso}} = 1.0$ & $-5^{+34}_{-33}$ & $34$ & $[-71, +63]$ & $24$ & $16.8/23$ & $0.819$ \\
\textit{Gaia} DR4-only new quasars $\times\kpr$ & $p_{\mathrm{qso}} = 1.0$ & $+60^{+65}_{-63}$ & $64$ & $[-60, +189]$ & $24$ & $17.1/23$ & $0.805$ \\
\colrule
\textit{Diagnostic auto$+$cross} ($\ell_{\mathrm{auto}}\ge 25$, mock excess) & $(1.0, 1.0)$ & $+30^{+24}_{-25}$ & $25$ & $[-21, +77]$ & $47$ & $34.9/46$ & $0.883$ \\
\textit{Diagnostic auto$+$cross} ($\ell_{\mathrm{auto}}\ge 16$, mock excess) & $(1.0, 1.0)$ & $+23^{+21}_{-22}$ & $22$ & $[-22, +63]$ & $62$ & $65.8/61$ & $0.313$ \\
\textit{Diagnostic auto$+$cross} ($\ell_{\mathrm{auto}}\ge 16$, stat.\ only) & $(1.0, 1.0)$ & $+24^{+20}_{-22}$ & $21$ & $[-20, +63]$ & $62$ & $66.7/61$ & $0.287$ \\
\end{tabular}
\end{ruledtabular}
\par\vspace{2pt}\footnotesize\raggedright
\textit{Notes.} We report medians, central intervals and 68\% half-widths $\sigma(\fnl)$. We evaluate the Hartlap-corrected $\chi^2$ at the median. The ten external priors give $31+10-11=30$ degrees of freedom and a penalty of 1.1 for the primary fit. The final block adds internal spectra as diagnostics and excludes \texttt{QSO-1} auto-power.
\end{table*}

\textit{Analysis choices.}
This analysis was not blinded.
An earlier configuration---using $52''$ \texttt{HEALPix}-cell SDSS matching, smoothed templates from $9.9\times10^5$ stars on $\fsky^{\rm active}=0.493$, an approximate $G_{\rm proxy}\leq20.65$ cut, a fixed-theory Knox covariance, and PR4+ACT $\kcmb$ fusion---gave $\fnl=-31.8\pm29.5$.
Enforcing a uniform $k_{\max}=0.32\hMpc$ against $\kpr$ on disjoint multipoles also updated the high-$\ell$ bias priors (shifting \texttt{UGC-Lo} from $1.08$ to $1.38$, \texttt{QSO-2} from $2.34$ to $2.11$, and \texttt{QSO-4} from $3.06$ to $3.90$).
Table~\ref{tab:waterfall} tracks the changes from that configuration to the final fit.
We fixed the selection, calibration, templates, covariance and sky splits in a versioned file before running the final chains.
The classifier, paired-sky, projection and per-sky coverage tests were motivated by those results and are exploratory.

\section{Results}
\label{sec:results}

\subsection{Null tests and parameter recovery}
\label{subsec:null_tests}

\textit{Rotated lensing maps.}
We shift the lensing field in Galactic longitude by 50 angles between $22^\circ$ and $338^\circ$, with and without reflection across the Galactic plane.
The harmonic transformation $\kappa_{LM}\rightarrow e^{-iM\Delta\phi}\kappa_{LM}$ preserves the latitude cut.
All six weighted mean cross-bandpowers are consistent with zero (Table~\ref{tab:transfer}).

The rotations also test the estimated errors [Fig.~\ref{fig:systematics_transfer}(b)].
For 31 degrees of freedom, the mean null $\chi^2$ is 40.2 with the fixed-theory Knox covariance, 31.7 with our simulation covariance and 30.8 with \texttt{NaMaster}.
None of the 100 rotations reaches the unrotated value of $153.1$ against the null of zero cross-correlation.

\textit{Injected signals.}
We test the full likelihood on 720 skies with realistic tracer densities, spatially varying completeness and excess large-scale tracer power (Appendix~\ref{app:methods}).
For each sky we recompute the covariance using 500 simulated lensing fields.
The nominal 68\% and 95\% intervals contain the input in $68.3\%$ and $94.0\%$ of trials.

Pooled coverage conceals a shift at positive input [Fig.~\ref{fig:systematics_transfer}(c)].
For injections of $-50$, 0 and $+50$, the mean posterior medians are $-47.63\pm1.93$, $-3.65\pm1.59$ and $+42.39\pm1.81$.
The errors here are standard errors of the mean over 240 skies per input.
The offset at zero is 0.14 times the mean 68\% half-width. At $+50$ the estimate falls short by $7.61$, or $0.26$ times that width.
Section~\ref{subsec:lvdb_crf4} tests whether the covariance weights contribute to this shift.

\begin{figure*}[t]
    \centering
    \includegraphics[width=0.95\textwidth]{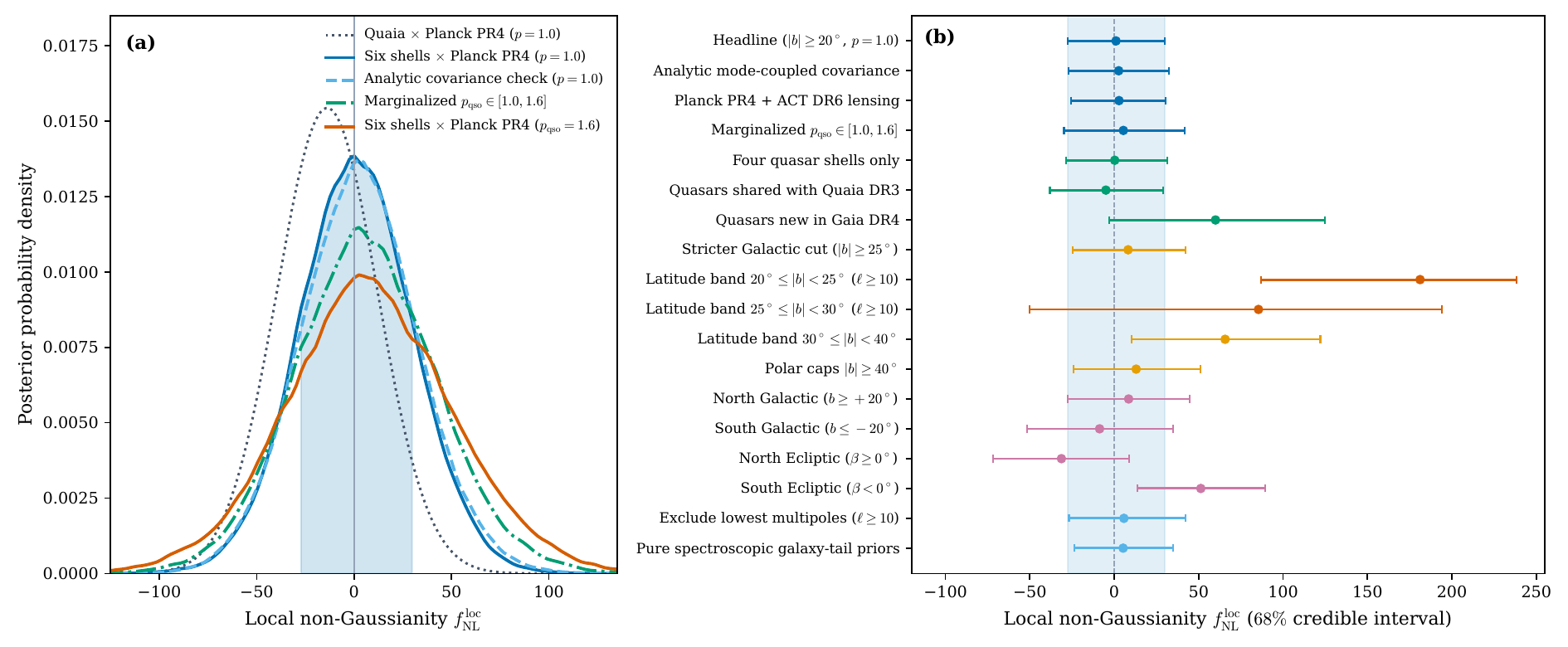}
    \caption{Sensitivity of $\fnl$ to analysis choices. (a) Varying the quasar response broadens the posterior. The analytic covariance gives a similar result to the simulation covariance. (b) Central 68\% intervals for the sky cuts, tracer subsets and calibration tests. The largest positive shift occurs in the narrow strip at $20^\circ\leq |b|<25^\circ$ (Sec.~\ref{subsec:ablations}).}
    \label{fig:posteriors_ablation}
\end{figure*}

\subsection{Constraints on \texorpdfstring{$\fnl$}{local non-Gaussianity}}
\label{subsec:auto_audit}

The galaxy and quasar cross-correlations with lensing agree with the $\fnl=0$ prediction calibrated on smaller scales (Table~\ref{tab:block_chi2} and Fig.~\ref{fig:spectra_interloper}).
The held-out galaxy--quasar band also agrees with the predicted low-redshift overlap.

For the quasar auto-spectra, agreement depends on redshift.
With full-catalog templates and a direct $G$ cut, the three shells above $z_{\rm QSOC}=1.1$ agree with the model over $16\leq\ell<56$.
Excess power persists in \texttt{QSO-1} [Fig.~\ref{fig:all_autospectra}(c)].
Sections~\ref{subsec:euclid_dr1_test} and~\ref{subsec:lvdb_crf4} examine its origin.

\begin{table*}[t]
\caption{Effect of sky coverage and stellar foregrounds on $\fnl$ (Sec.~\ref{subsec:ablations}).}
\label{tab:ablations}
\footnotesize
\begin{ruledtabular}
\begin{tabular}{lcccc}
Sky Split or Diagnostic Test ($p = 1.0$) & $\fnl$ ($68\%$ C.I.) & $\sigma(\fnl)$ & $\Delta\fnl$ (Subset Pull) & $\chi^2/\mathrm{dof}$ ($p$-val) \\
\colrule
\textit{Cumulative Galactic-latitude cuts and disjoint bands} & & & & \\
Strict mask ($|b|\ge 25^\circ$, $\fsky^{\mathrm{active}}=0.452$) & $+8^{+34}_{-33}$ & $34$ & $+7$ ($+0.4\sigma_{\mathrm{nest}}$) & $29.3/30$ ($0.501$) \\
High-latitude polar cap $|b| \ge 40^\circ$ ($\ell\ge 4$) & $+13^{+38}_{-37}$ & $38$ & $+12$ ($+0.5\sigma_{\mathrm{nest}}$) & $30.1/30$ ($0.460$) \\
Latitude band $20^\circ \le |b| < 25^\circ$ ($\ell\ge 10$) & $+181^{+57}_{-94}$ & $76$ & $+180$ ($+2.6\sigma_{\mathrm{nest}}$) & $37.8/24$ ($0.037$) \\
Latitude band $25^\circ \le |b| < 30^\circ$ ($\ell\ge 10$) & $+85^{+109}_{-136}$ & $122$ & $+84$ ($+0.7\sigma_{\mathrm{nest}}$) & $43.5/24$ ($0.009$) \\
Latitude band $30^\circ \le |b| < 40^\circ$ ($\ell\ge 4$) & $+66 \pm 56$ & $56$ & $+65$ ($+1.3\sigma_{\mathrm{nest}}$) & $33.2/30$ ($0.314$) \\
Four-band inverse-variance mean & $+53 \pm 28$ & $28$ & $+52$ & $4.1/3$ ($0.248$) \\
\colrule
\textit{Galactic and ecliptic hemispheres} & & & & \\
North Galactic hemisphere ($b \ge +20^\circ$) & $+9 \pm 36$ & $36$ & $+8$ ($+0.3\sigma_{\mathrm{nest}}$) & $31.2/30$ ($0.407$) \\
South Galactic hemisphere ($b \le -20^\circ$) & $-9 \pm 43$ & $43$ & $-10$ ($-0.3\sigma_{\mathrm{nest}}$) & $23.3/30$ ($0.804$) \\
North Ecliptic hemisphere ($\beta \ge 0^\circ$, $|b|\ge 20^\circ$) & $-31^{+40}_{-41}$ & $40$ & $-32$ ($-1.1\sigma_{\mathrm{nest}}$) & $26.6/30$ ($0.646$) \\
South Ecliptic hemisphere ($\beta < 0^\circ$, $|b|\ge 20^\circ$) & $+51 \pm 38$ & $38$ & $+50$ ($+2.0\sigma_{\mathrm{nest}}$) & $22.7/30$ ($0.827$) \\
\colrule
\textit{Low-multipole and stellar-template tests} & & & & \\
Contiguous $|b|\ge 20^\circ$ with $\ell \ge 10$ only & $+6^{+37}_{-33}$ & $35$ & $+5$ ($+0.2\sigma_{\mathrm{nest}}$) & $12.5/24$ ($0.974$) \\
Contiguous $|b|\ge 20^\circ$ with $\ell \ge 16$ only & $-6 \pm 39$ & $39$ & $-8$ ($-0.3\sigma_{\mathrm{nest}}$) & $8.1/18$ ($0.977$) \\
Remove stellar template from $\kpr$ (pixel WLS) & $+4^{+30}_{-29}$ & $29$ & $+3$ & $19.6/30$ ($0.927$) \\
Remove stellar template from $\kpr$ ($2\le\ell<16$) & $+4^{+32}_{-29}$ & $30$ & $+3$ & $21.5/30$ ($0.873$) \\
Marginalize free stellar-template amplitude $A_{\mathrm{star}}$ & $-3 \pm 28$ & $28$ & $-4$ & $16.9/29$ ($0.963$) \\
\end{tabular}
\end{ruledtabular}
\par\vspace{2pt}\footnotesize\raggedright
\textit{Notes.} Shifts are relative to the six-shell fit at $|b|\geq20^\circ$ and $p=1$. We report nested shifts in units of $\sigma_{\rm nest}=(\sigma_{\rm sub}^2-\sigma_{\rm full}^2)^{1/2}$ when $\sigma_{\rm sub}>\sigma_{\rm full}$. For the two narrowest latitude bands we use $\ell\geq10$ because the mask makes the lowest band poorly conditioned.
\end{table*}

\begin{figure*}[t]
    \centering
    \includegraphics[width=0.95\textwidth]{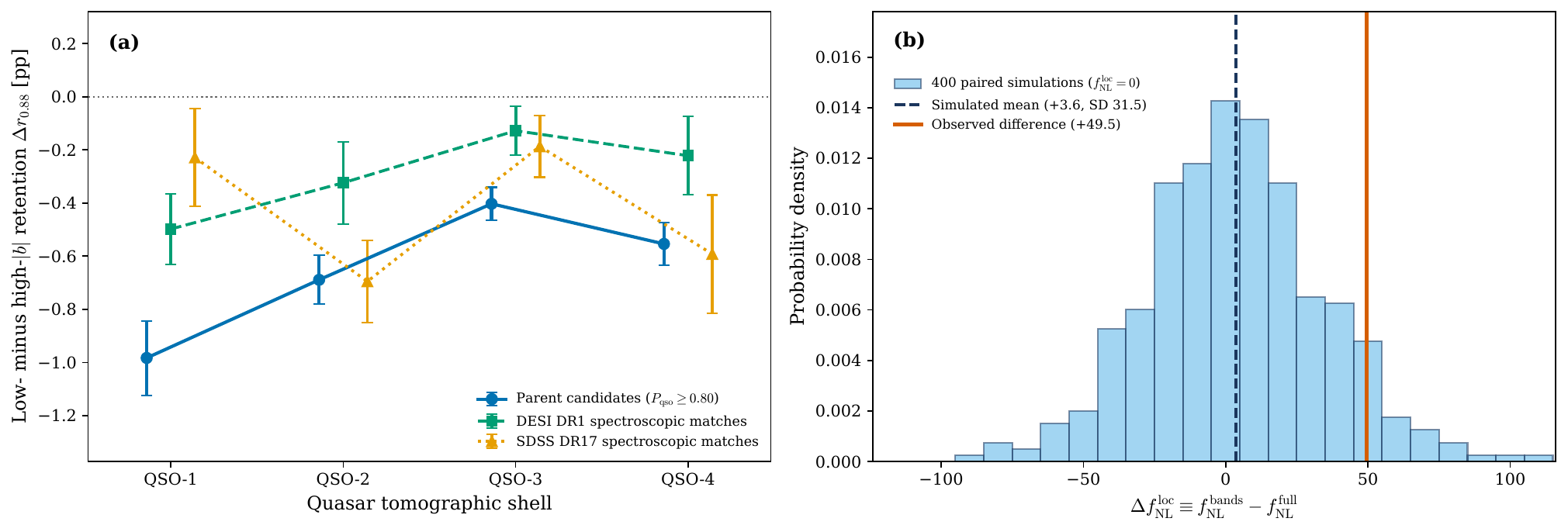}
    \caption{Quasar selection and the latitude split. (a) Difference in retention between $20^\circ\leq|b|<30^\circ$ and $|b|\geq40^\circ$ after matching redshift, magnitude and color. Error bars use 600 spatial bootstrap samples. (b) Difference between the four-band and contiguous estimates of $\fnl$ for 400 paired skies at zero input, with the observed covariances held fixed. The vertical lines mark the simulated mean (dashed) and the data (solid).}
    \label{fig:latitude_diagnostics}
\end{figure*}

\begingroup
\clubpenalty=10000
\predisplaypenalty=10000
\textit{Primary constraints.} From the six tracer--lensing cross-spectra we obtain
\begin{align}
\fnl &= +1^{+29}_{-28} \quad (p_{\mathrm{gal}} = 1.0,\, p_{\mathrm{qso}} = 1.0), \label{eq:res_p10} \\
\fnl &= +7^{+43}_{-41} \quad (p_{\mathrm{gal}} = 1.0,\, p_{\mathrm{qso}} = 1.6), \label{eq:res_p16} \\
\fnl &= +5^{+37}_{-35} \quad (p_{\mathrm{qso}} \sim \mathcal{U}[1.0, 1.6]), \label{eq:res_pmarg}
\end{align}
where we quote medians and central 68\% intervals. The fiducial fit gives $\chi^2=20.4$ for 30 degrees of freedom.
\par\endgroup
Three checks identify which data constrain $\fnl$ (Table~\ref{tab:headline_fnl} and Fig.~\ref{fig:posteriors_ablation}).
\begin{points}
\item \textit{Angular scales.} Excluding $4\leq\ell<10$ broadens the interval and shifts the median by only five units.
\item \textit{Redshift range.} The three highest-redshift quasar shells alone give $\fnl=-3^{+30}_{-31}$, nearly matching the precision of the full sample.
\item \textit{Tracer selection.} Splitting these quasars by QSOC quality does not improve precision.
\end{points}

At $p=1$, propagating the Table~\ref{tab:shells} priors through $b_{\phi,a}=2\delta_c(b_{1,a}-p_a)$ gives $b_{\phi,a}=\{1.27\pm0.31, 1.25\pm0.27, 2.54\pm0.48, 3.73\pm0.44, 6.22\pm0.64, 9.79\pm1.36\}$ across the six primary shells. Near $\fnl=0$, $b_{1,a}$ sets the amplitude and the $b_{\phi,a}$ term is small~\cite{Barreira2020,Barreira2022}. Fixing the biases reduces $\sigma(\fnl)$ from 28.7 to 27.8 (Table~\ref{tab:full_ablations}).

\begin{figure*}[t]
    \centering
    \includegraphics[width=0.95\textwidth]{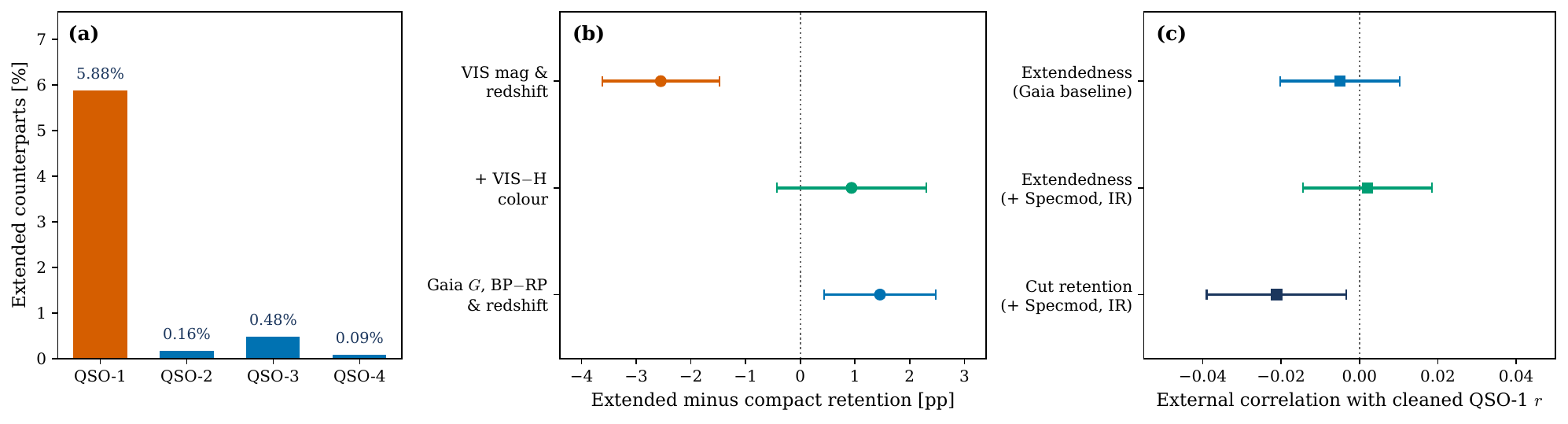}
    \caption{\textit{Euclid} tests of host morphology. (a) Fraction of high-quality VIS counterparts classified as extended. (b) Extended minus compact retention in the \textit{Gaia} sample under three choices of photometric controls. Errors account for clustering within 77 sky blocks. (c) Correlation of cleaned \texttt{QSO-1} density with predicted morphology or selection outside the \textit{Euclid} footprint, over $16\leq\ell<56$.}
    \label{fig:euclid_dr1_test}
\end{figure*}

\subsection{Sky coverage and foreground sensitivity}
\label{subsec:ablations}

\textit{Does the result depend on where we look?}
Raising the Galactic latitude cut or fitting the two Galactic hemispheres separately changes the result by at most $0.5\sigma_{\rm nest}$, where $\sigma_{\rm nest}=(\sigma_{\rm sub}^2-\sigma_{\rm full}^2)^{1/2}$ (Table~\ref{tab:ablations}).
The narrower cuts show more structure [Fig.~\ref{fig:posteriors_ablation}(b)].
The $20^\circ\leq|b|<25^\circ$ strip shifts upward by $2.6\sigma_{\rm nest}$, the adjacent strip fits poorly ($p=0.009$), and the southern ecliptic hemisphere shifts upward by $2.0\sigma_{\rm nest}$.

Combining four disjoint latitude bands by inverse variance gives $\fnl=+53\pm28$, well above the contiguous-sky median of $+1$.
A weighted linear fit against quasar-weighted $|b|$ across the four bands gives $d\fnl/d|b|=-3.6\pm1.9\,{\rm deg}^{-1}$ (two-sided $p=0.063$).
Removing the lowest multipoles from the contiguous fit changes the median by at most eight units.
Splitting the footprint also drops wide-angle pairs spanning different bands and requires a separate mean and mask taper per band, whose scatter we measure with paired simulations.

\textit{Does classification explain the difference?}
Among candidates with $P_{\rm qso}\geq0.80$, we measure the fraction passing the final threshold of 0.88.
At fixed redshift, magnitude and color, the low-latitude sample loses an additional 0.40--0.98 percentage points across the four shells, with the same trend in DESI and SDSS [Fig.~\ref{fig:latitude_diagnostics}(a)], yet varying the cut from 0.80 to 0.99 changes the four-band minus contiguous contrast by only six units.

We evaluate both fits with the same numerical integration used for the simulations (Appendix~\ref{app:methods}).
This gives $\Delta\fnl=+50.9-1.4=+49.5$.
With the observed covariances held fixed, $44$ of 400 paired skies at zero input have an absolute difference at least this large [$11.0\%$, Fig.~\ref{fig:latitude_diagnostics}(b)].
The simulated scatter depends on the covariance prescription, as discussed in Appendix~\ref{app:methods}.

\textit{Does the lensing map correlate with foregrounds?}
We find no significant correlation of $\kpr$ with dust or scanning templates.
The stellar-density template shows a weak anticorrelation in the lowest band ($r_b\equiv\hat C_b^{XT}/\sqrt{\hat C_b^{XX}\hat C_b^{TT}}=-0.20$, six-band $p=0.034$).
Removing it from the lensing map or fitting a free leakage amplitude shifts $\fnl$ by at most four units (Table~\ref{tab:ablations}).

Cleaning the tracer maps matters much more.
Without it, the median rises to $+75$ and the scatter across raw-map realizations nearly doubles.
Table~\ref{tab:full_ablations} compares the remaining changes in calibration and modeling.
Omitting the $z<0.40$ galaxy tail ($f_{\rm low}\equiv0$) shifts $\fnl$ by $+5$, compared with $\sim+22$ if coarse $52''$ \texttt{HEALPix}-cell matching is used.
A stricter cut ($\texttt{flags\_qsoc}\leq16$ and fractional redshift error $\leq0.12$) retains three quarters of the quasars and gives the largest selection shift ($+21$).

\section{Discussion and forecasts}
\label{sec:discussion}

\subsection{Comparison with other measurements}
\label{subsec:survey_comp}

For $p=1$, our 68\% interval on $\fnl$ ($+1^{+29}_{-28}$) is about $5.6$ times as wide as that from the \textit{Planck} temperature and polarization bispectrum ($-0.9\pm5.1$)~\cite{Planck2018PNG}.
We probe the same coupling between long and short modes through the $k^{-2}$ correction to galaxy and quasar bias [Eq.~(\ref{eq:scale_dep_bias})].

This correction is largest at low multipoles, where our footprint contains few independent modes.
Excluding the lowest band ($4\leq\ell<10$) increases the 68\% half-width from 29 to 35 (Table~\ref{tab:headline_fnl}).
Quasar shot noise and lensing reconstruction noise further limit the precision.
Additive foregrounds uncorrelated with lensing leave the mean cross-spectrum unchanged but still increase its variance.

Our 95\% interval $[-56,+59]$ includes the small signal expected from canonical single-field slow-roll inflation~\cite{Maldacena2003,CreminelliZaldarriaga2004} and disfavors $|\fnl|\gtrsim60$ for $p=1$~\cite{Bartolo2004}.
Three-dimensional clustering gives tighter constraints.
The eBOSS DR16 quasars yield $-12\pm21$ at $p=1.6$~\cite{Mueller2022eBOSS}.
DESI DR1 power spectra give $-3.6^{+9.0}_{-9.1}$ for $p_{\rm LRG}=1$ and $p_{\rm QSO}=1.6$, or $+3.5^{+10.7}_{-7.4}$ for $p=1$~\cite{Chaussidon2025DESI}.
A multi-tracer analysis of DESI DR1 gives $2.1^{+8.8}_{-8.3}$~\cite{RosadoMarin2026DESICross}.

Among lensing cross-correlations, our precision matches that of DESI Legacy quasar targets, which yield $-18^{+29}_{-27}$ at $p=1$ and $-26^{+45}_{-40}$ at $p=1.6$~\cite{Krolewski2024DESIPNG}.
At $p=1$, Legacy luminous red galaxies give $39^{+40}_{-38}$ from cross-spectra alone and $24^{+20}_{-21}$ with auto-spectra~\cite{BermejoCliment2025DESILRG}.
Spectroscopic DESI DR1 quasars give $6^{+20}_{-24}$ at $p=1$ and $2^{+28}_{-34}$ at $p=1.6$~\cite{Chiarenza2026DESIQSOxPR4}.

The closest comparison is \textit{Quaia} DR3, which gives $-13.8^{+26.7}_{-25.0}$ from PR4 cross-spectra alone at $p=1$~\cite{Fabbian2026QuaiaPNG}.
Adding auto-spectra gives $-20.5^{+19.0}_{-18.1}$~\cite{Fabbian2026QuaiaPNG}, and including angular redshift fluctuations gives $-3\pm14$~\cite{BermejoCliment2026QuaiaARF}.
Our optical selection from space requires neither ground-based imaging nor infrared photometry.
The two analyses share the lensing sky and 74.7\% of our quasars.
With our quality and dust cuts, unweighted shells and low-$\ell$ cuts, the shared quasars give $-5^{+34}_{-33}$.
Adding 215,000 quasars unique to our DR4 selection ($+60^{+65}_{-63}$ on their own) reduces the quasar-only uncertainty from 34 to 30 (Table~\ref{tab:headline_fnl}).

Can we gain precision by recovering the clustering signal in \texttt{QSO-1}?
The excess is confined to the lowest-redshift shell, where extended host emission is strongest.

\begin{figure*}[t]
    \centering
    \includegraphics[width=0.96\textwidth]{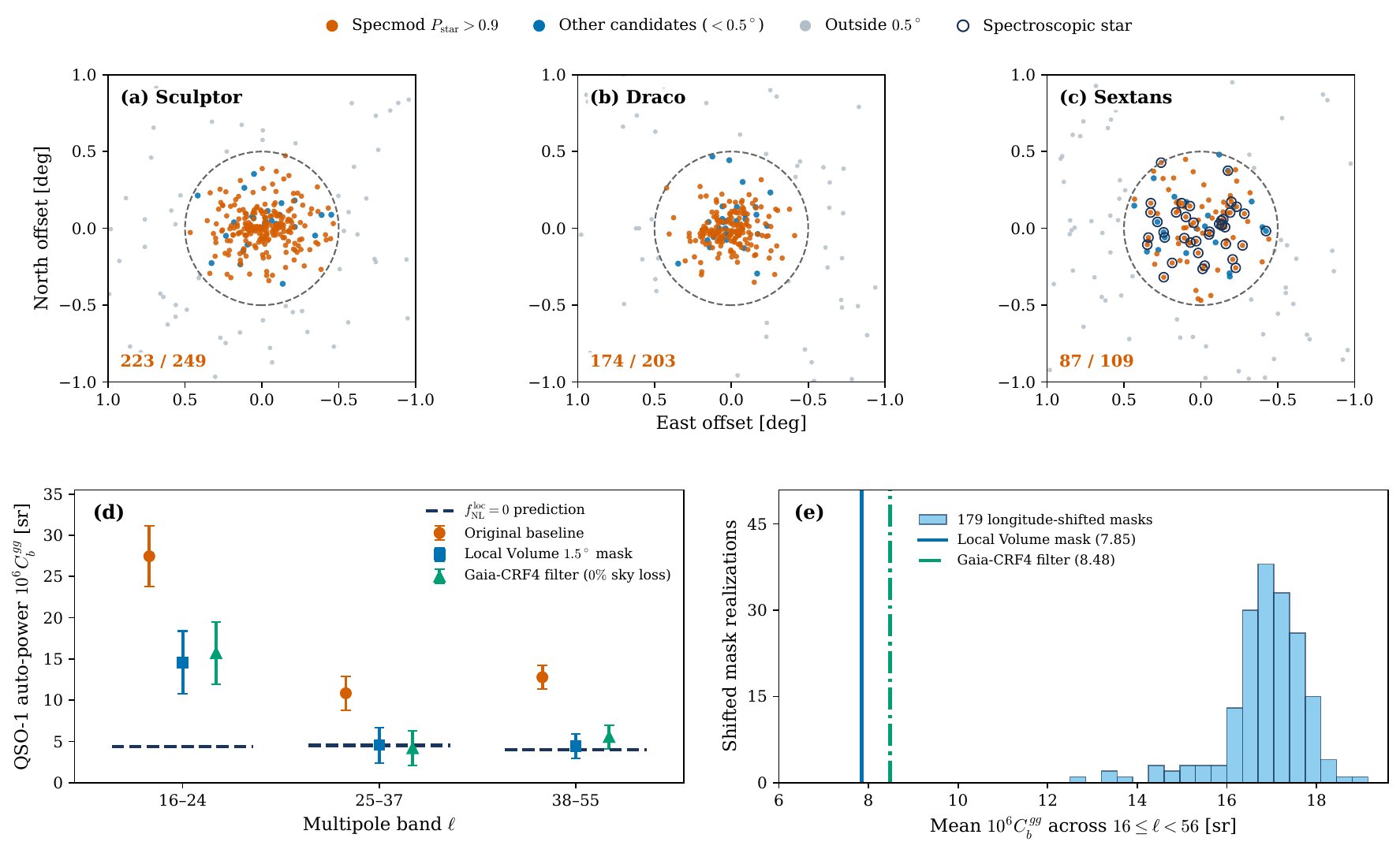}
    \caption{Local concentrations of stars in \texttt{QSO-1}. (a)--(c) Candidates near Sculptor, Draco and Sextans. Each ratio counts sources with \texttt{Specmod} stellar probability above 0.9 among all candidates within $0.5^\circ$ (dashed circles). Open rings identify spectroscopically classified stars. (d) Auto-power before cleaning these concentrations (circles), after masking nearby systems (squares) and after requiring astrometric stationarity (triangles). Horizontal bars show the $\fnl=0$ prediction. Errors are statistical Knox uncertainties. (e) Both selections give lower mean power at $16\leq\ell<56$ than any of the 179 longitude shifts of the Local Volume mask.}
    \label{fig:q1_lvdb_crf4}
\end{figure*}

\subsection{Does host morphology explain the excess?}
\label{subsec:euclid_dr1_test}

An extended host galaxy can affect how \textit{Gaia} records and fits an active nucleus.
We test this with \textit{Euclid} DR1-Foundation imaging over $\sim1,900\,{\rm deg}^2$~\cite{EuclidMellier2025,EuclidDR1Expsup2026}: of $95,929$ selected quasars in the footprint, $92,687$ have isolated counterparts within $0.5''$ and $39,967$ pass VIS quality cuts (Appendix~\ref{app:v4_details}).

We classify a source as extended when its single-S\'ersic fit gives $R_{\rm e}\geq0.2''$, $R_{\rm e}>3\sigma_R$ and point-source probability $<0.5$ ($>0.96$ for compact controls).
The extended fraction rises from $0.09$--$0.48\%$ in \texttt{QSO-2..4} to $5.88\%$ in \texttt{QSO-1} [Fig.~\ref{fig:euclid_dr1_test}(a)], and all five spectroscopically classified extended quasars show more PSF-subtracted VIS light at $0.4''$--$1.5''$ than matched compact controls.

We test whether this higher fraction of extended hosts can explain the excess clustering.
\begin{points}
\item \textit{Selection.} Among 7,073 parent candidates, extended sources pass the final cuts less often at fixed VIS magnitude and redshift. The difference is consistent with zero after controlling for color [Fig.~\ref{fig:euclid_dr1_test}(b)]. We find no scan-angle quadrupole among 347 elongated hosts.
\item \textit{Removal.} We remove the $609$ extended sources on the unmasked sky and refit the completeness model. The change in auto-power over $16\leq\ell<56$ differs by only $+0.14\times10^{-6}\,{\rm sr}$ from 199 photometrically matched random removals ($p=0.325$).
\item \textit{Prediction outside the footprint.} A gradient-boosted classifier using \textit{Gaia} photometry, quality metrics, \texttt{Specmod} and infrared scores predicts extendedness with a held-out area under the ROC curve of $0.875$. Across $239,206$ external \texttt{QSO-1} candidates, the predicted field is uncorrelated with cleaned density ($r=0.002\pm0.016$) [Fig.~\ref{fig:euclid_dr1_test}(c)].
\end{points}
The predicted distribution of extended hosts therefore fails to explain the excess power in \texttt{QSO-1}.

\begin{figure*}[t]
    \centering
    \includegraphics[width=0.98\textwidth]{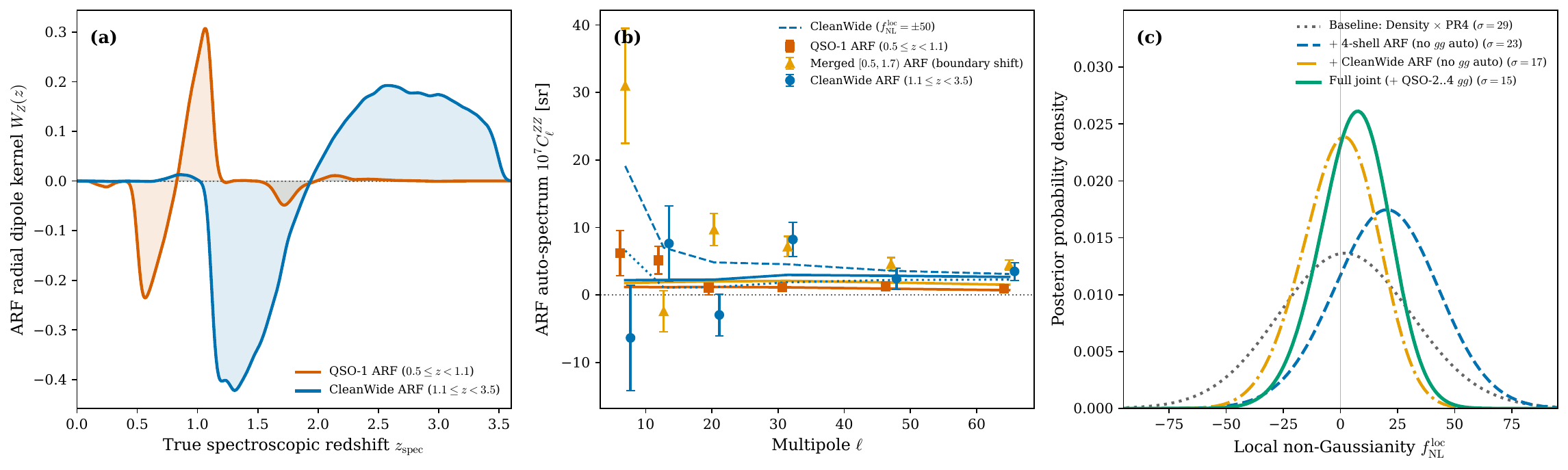}
    \caption{Exploratory constraints from angular redshift fluctuations. (a) The signed redshift kernels for \texttt{QSO-1} and the wider, higher-redshift \texttt{CleanWide} shell each integrate nearly to zero. (b) Their auto-spectra agree with the zero-PNG model down to $\ell=4$. Merging across $z_{\rm QSOC}=1.1$ produces excess power (triangles). (c) Posterior densities at $p=1$. Redshift fluctuations improve the precision most when the three higher-redshift shells are combined. The full joint fit also includes their density auto-spectra at $\ell\geq16$.}
    \label{fig:arf_recovery}
\end{figure*}

\subsection{Recovering quasar clustering by removing foreground stars}
\label{subsec:lvdb_crf4}

The densest \texttt{QSO-1} pixels point to a different explanation.
They coincide with nearby dwarf galaxies and globular clusters, where faint stars pass the quasar cuts in localized groups that smooth completeness templates cannot remove.

Within $0.5^\circ$ of Sculptor, Draco and Sextans, 80--90\% of the selected candidates have \texttt{Specmod} stellar probabilities above 0.9 [Fig.~\ref{fig:q1_lvdb_crf4}(a)--(c); Appendix~\ref{app:v4_details}].
Spectroscopy identifies 39 of 42 candidates in Sextans as stars.
The groups' proper motions are close to those of the host dwarfs~\cite{PaceErkalLi2022}, and all 42 high-probability stars with clean \textit{Euclid} detections are point-like.

We test this interpretation in two ways [Fig.~\ref{fig:q1_lvdb_crf4}(d)--(e)].
\begin{points}
\item \textit{Mask nearby systems.}
We exclude a radius of $1.5^\circ$ around 588 galaxies and clusters within 1 Mpc in the Local Volume Database v1.1.3~\cite{PaceLVDB2024}.
This costs $4.21\%$ of $\sum_p W_p^2$ and lowers the mean auto-power over $16\leq\ell<56$ from $17.03$ to $7.85$ in units of $10^{-6}\,{\rm sr}$.
All 179 masks shifted in Galactic longitude by nonzero multiples of $2^\circ$ give higher power.
\item \textit{Select stationary sources.}
We use the \textit{Gaia} flag \texttt{gaia\_crf\_source} to select objects with parallax and proper motion consistent with zero~\cite{GaiaCRF3Klioner2022}.
This cut retains $97.27\%$ of \texttt{QSO-1} and the full footprint.
Of the $606$ rejected objects with spectra, $88.9\%$ are stars.
The reweighted stellar fraction falls from $0.61\%$ to $0.05\%$, and the mean auto-power falls to $8.48$ in the same units.
\end{points}
Both selections bring \texttt{QSO-1} into agreement with the model at $25\leq\ell<74$ (Appendix~\ref{app:v4_details}), while low multipoles remain sensitive to faint sources ($4\leq\ell<10$ cross-shell power roughly doubles from $G\leq20$ to $20<G\leq20.65$).

\textit{What do the recovered bands contribute?}
We recalibrate all six shells on the Local Volume mask---selection functions, $dn_a/dz$, count slopes, bias and interloper priors, and transfers ($263,835$ \texttt{QSO-1} sources, $90,896$ spectra).

After recalibration, the two bands spanning $25\leq\ell<56$ have auto-powers of $4.70$ and $4.43$, compared with predictions of $4.57$ and $4.09$ in units of $10^{-6}\,{\rm sr}$.
The two bands agree with the model ($p=0.766$ from 400 mocks). At $16\leq\ell<25$, the measured value remains high ($12.86$ versus $4.42$, $p=0.025$).
In 512 paired simulations, the change in the two recovered bands between $\fnl=-50$ and $+50$ is $0.994\pm0.009$ times the predicted change.

Adding these bands to the 31 masked cross-bandpowers shifts the median from $+4.84$ to $+4.88$ and narrows the 68\% interval by $0.33\%$.
We use 500 lensing realizations per sky for the cross-spectra and 500 separate joint mocks for the auto and mixed covariance blocks.

\textit{Can we recover the injected $\fnl$?} We test the full fit separately on 720 masked skies.
The 68\% and 95\% intervals cover the input in $65.3\%$ and $95.6\%$ of trials.
For inputs of $-50$, 0 and $+50$, the mean posterior medians are $-48.6\pm2.1$, $-4.9\pm1.8$ and $+37.1\pm1.9$; the $+50$ shortfall persists with cross-spectra alone ($+36.9\pm1.9$).

\textit{Do the covariance weights contribute?} Exchanging cross-spectrum covariances cyclically among skies at the same input raises the joint mean to $+44.1\pm2.1$.
Using a covariance from 500 independent skies gives $+45.4\pm2.1$.
These tests suggest that a sky's tracer power affects the weights assigned to its own measurements.
Given the residual bias, the small gain in precision and the choice of bands after inspecting the data, we use the recovered auto-spectra only as a consistency check.

\subsection{Angular redshift fluctuations and survey forecasts}
\label{subsec:arf_forecasts}

Can we use the largest angular scales without relying on the density auto-spectra?
We explore angular redshift fluctuations (ARF)~\cite{HernandezMonteagudo2021ARF,BermejoCliment2026QuaiaARF}, weighting each quasar by its redshift relative to the shell mean,
\[
 Z_a(\hat{\mathbf n}_p)=
 \frac{\sum_{k\in p}(z_{{\rm QSOC},k}-\bar z_a)}{\bar N_a S_a(\hat{\mathbf n}_p)} .
\]
The signed spectroscopic kernel $W_{Z,a}$ integrates nearly to zero. A completeness change that affects all redshifts equally therefore largely cancels [Fig.~\ref{fig:arf_recovery}(a)].

We project out the templates by weighted least squares ($\lambda_2=25$, lowest-band transfer $T_0^{ZZ}=0.66$).
We estimate shot noise for all density and redshift pairs with 200 random sign assignments at the object level and project the kernels with spherical Bessel functions.

The four individual shells and the combined higher-redshift sample (\texttt{CleanWide}, 734,561 quasars at $1.1\leq z_{\rm QSOC}<3.5$) agree with the $\fnl=0$ model over $4\leq\ell<56$ (Appendix~\ref{app:v4_details}).
Merging across the $z_{\rm QSOC}=1.1$ boundary into $[0.5,1.7)$ produces a strong excess ($\chi^2=35.11$ for five degrees of freedom) [Fig.~\ref{fig:arf_recovery}(b)].
This is consistent with a change in stellar contamination or faint-source selection across that boundary.

\textit{Exploratory constraints.}
The broad lensing kernel averages over the sign change in $W_Z$, leaving $C_\ell^{Z\kappa}$ with little weight, whereas $C_\ell^{ZZ}$ and $C_\ell^{gZ}$ carry strong sensitivity in \texttt{CleanWide} [Fig.~\ref{fig:arf_recovery}(c)].

For \texttt{QSO-1} and \texttt{CleanWide}, adding $C_\ell^{Z\kappa}$ and $C_\ell^{ZZ}$ from $\ell=4$ and $C_\ell^{gZ}$ from $\ell=16$ gives $\fnl=0^{+16}_{-17}$ at $p=1$.
Including the three higher-redshift density auto-spectra from $\ell=16$ gives $+6^{+15}_{-16}$ (comparable to \textit{Quaia}~\cite{BermejoCliment2026QuaiaARF}), or $+6^{+21}_{-22}$ for $p_{\rm qso}=1.6$.
These estimates remain exploratory pending simulations of color-dependent depth.

\textit{Forecast.}
Combining \textit{Gaia} DR4, the full \textit{Euclid} Wide Survey~\cite{EuclidMellier2025}, \textit{unWISE}~\cite{Schlafly2019unWISE} and Simons Observatory lensing~\cite{SimonsObsAde2019,SimonsObsAbitbol2025}, we forecast $\sigma(\fnl)=24$ from cross-spectra at $p=1$, or $14$ with calibrated joint tomography to $\ell\geq10$.

\textit{Reducing sample variance.}
Splitting quasars by QSOC quality did not improve our constraint (Table~\ref{tab:headline_fnl}).
A future analysis could use DESI spectra and \textit{Euclid} morphologies to select two dense galaxy populations in the same volume.
If their ratios $b_\phi/b_1$ differ, comparing their clustering can reduce sample variance while retaining sensitivity to $\fnl$~\cite{Seljak2009,BarreiraKrause2023,Sullivan2023}.
Inferring $\fnl$ would require calibrating each population's response in simulations that reproduce the survey selection.
\textit{Gaia} astrometry could reveal differential stellar contamination that mimics the signal.

\section{Conclusions}
\label{sec:conclusions}

Using 1.95 million optically selected \textit{Gaia} DR4 sources and \textit{Planck} PR4 lensing, we find $\fnl=+1^{+29}_{-28}$ for a universal halo response.
Marginalizing over the quasar response gives $+5^{+37}_{-35}$.
Both results are consistent with Gaussian primordial perturbations.

\begin{points}
\item \textit{Which tracers matter most?} The three higher-redshift quasar shells nearly match the precision of the full sample.
\item \textit{How well do we recover injected signals?} Pooled coverage is close to nominal, yet the fit underestimates $\fnl$ at $+50$. Estimating the weights from the same sky may contribute to this bias.
\item \textit{What explains the excess in \texttt{QSO-1}?} Extended hosts are more common at low redshift, but their predicted distribution does not trace the excess. Masking nearby stellar systems or selecting stationary sources restores the expected auto-power at $25\leq\ell<74$.
\end{points}
The recovered bands add little precision. Angular redshift fluctuations yield exploratory uncertainties of 15--17 at $p=1$, pending tests of color-dependent survey depth. Our primary constraint therefore uses lensing cross-spectra alone.

\section*{Data and code availability}

The ESA archive (\url{https://gea.esac.esa.int/tap-server/tap/sync}) provides the \textit{Gaia} DR4 tables \texttt{gaia\_source}, \texttt{galaxy\_candidates} and \texttt{qso\_candidates}.
We use \textit{Euclid} DR1-Foundation MER catalogs and VIS mosaics (\url{https://euclid.esac.esa.int/dr/dr1/expsup/master.html}), the Local Volume Database v1.1.3 (\url{https://github.com/apace7/local_volume_database}) and \textit{Quaia} DR3 (\texttt{quaia\_G20.5.fits}, \url{https://zenodo.org/records/10403370}).
Spectra come from SDSS DR17 \texttt{SpecObj} (\url{https://skyserver.sdss.org/dr17}) and DESI DR1 Iron LSScats v1.5 (\url{https://data.desi.lbl.gov/public/dr1/survey/catalogs/dr1/LSS/iron/LSScats/v1.5/}).
We use the public \textit{Planck} PR4 lensing harmonics and mask (\url{https://github.com/carronj/planck_PR4_lensing}), and the ACT DR6 lensing and SFD dust maps from NASA LAMBDA (\url{https://lambda.gsfc.nasa.gov/}).

We generated the figures and tables with pipeline version \texttt{gaia-dr4-fnl-v4-20261220} (configuration SHA-256 prefix \texttt{02939f6eb6}); the archive includes scripts, templates and a reproduction notebook.

\begin{acknowledgments}
We acknowledge the European Space Agency (ESA) for \textit{Gaia} DR4 (\url{https://www.cosmos.esa.int/gaia}, ESAC TAP) and ESA and the \textit{Euclid} Consortium for DR1-Foundation (IRSA and ESAC).
We also used the Local Volume Database~\cite{PaceLVDB2024}, \textit{Planck} PR4 (\texttt{NPIPE}), ACT DR6 and SFD products from NASA LAMBDA, Dark Energy Spectroscopic Instrument DR1 and Sloan Digital Sky Survey IV DR17.

We used \texttt{healpy}/\texttt{HEALPix}~\cite{Gorski2005HEALPix}, \texttt{NaMaster}~\cite{Alonso2019NaMaster}, \texttt{emcee}~\cite{ForemanMackey2013emcee}, \texttt{NumPy}, \texttt{SciPy}, \texttt{Astropy}, and \texttt{scikit-learn}.
\end{acknowledgments}

\appendix

\section{Completeness, covariance and simulations}
\label{app:methods}

\begin{table*}[t]
\caption{Cumulative changes from the preliminary analysis to the primary fit. Each row retains all preceding changes.}
\label{tab:waterfall}
\footnotesize
\begin{ruledtabular}
\begin{tabular}{lcccc}
Cumulative Pipeline Configuration ($p = 1.0$) & $\fnl$ ($68\%$ C.I.) & $\sigma(\fnl)$ & Step $\Delta\fnl$ & $\chi^2/\mathrm{dof}$ \\
\colrule
0. Preliminary configuration (PR4+ACT, theory-Knox cov., $\fsky^{\mathrm{active}}=0.493$) & $-30.0^{+28.6}_{-28.3}$ & $28.5$ & --- & $35.4/29$ \\
1. $+$ 500-simulation lensing covariance \& Student-$t$ likelihood & $+48.9^{+44.9}_{-44.5}$ & $44.7$ & $+78.9$ & $26.7/29$ \\
2. $+$ \textit{Planck} PR4-only lensing (omit ACT DR6 fusion) & $+44.8^{+46.4}_{-48.5}$ & $47.5$ & $-4.1$ & $27.5/29$ \\
3. $+$ Direct $G \le 20.65$ quasar cut \& empirical $s_{\mathrm{mag}}$ & $+64.8^{+52.8}_{-49.8}$ & $51.3$ & $+20.0$ & $28.7/29$ \\
4. $+$ $1.5''$ DESI$+$SDSS reweighted $dn/dz$ \& galaxy-tail priors & $+67.6^{+50.8}_{-50.3}$ & $50.6$ & $+2.8$ & $27.5/29$ \\
5. $+$ Full-catalog ($1.83\times 10^9$-star) templates \& 320-mock transfer & $+20.8^{+38.1}_{-38.7}$ & $38.4$ & $-46.8$ & $21.3/29$ \\
6. $+$ Full-catalog reddening mask ($\fsky^{\mathrm{active}}: 0.493 \to 0.542$) & $+0.7^{+32.9}_{-33.5}$ & $33.2$ & $-20.2$ & $17.2/29$ \\
7. $+$ Uniform $k_{\max} = 0.32\hMpc$ PR4 bias priors (\texttt{QSO-4}: $3.06 \to 3.90$) & $+5.5^{+28.4}_{-31.5}$ & $30.0$ & $+4.8$ & $17.9/29$ \\
8. $+$ \texttt{UGC-Lo} third bandpower ($16 \le \ell < 25$; $N_{\mathrm{data}} = 31$) & $+1.9^{+31.0}_{-31.0}$ & $31.0$ & $-3.6$ & $20.4/30$ \\
9. $+$ Matter-domination growth normalization $D_{\mathrm{md}}(0) = 0.7847$ & $+2.9^{+30.0}_{-30.9}$ & $30.4$ & $+1.0$ & $20.5/30$ \\
\end{tabular}
\end{ruledtabular}
\par\vspace{2pt}\footnotesize\raggedright
\textit{Notes.} These shorter runs use 2,400 steps. The first and last rows reproduce the preliminary and final long-chain medians to within $0.06\sigma$.
\end{table*}

\begin{table*}[t]
\caption{Sensitivity of the six-shell result to changing one assumption at a time. Each row starts from the final configuration.}
\label{tab:full_ablations}
\footnotesize
\begin{ruledtabular}
\begin{tabular}{lcccc}
Modeling or Pipeline Variant ($p = 1.0$, $|b| \ge 20^\circ$) & $\fnl$ ($68\%$ C.I.) & $\sigma(\fnl)$ & $\Delta\fnl$ & $\chi^2/\mathrm{dof}$ ($p$-val) \\
\colrule
\textit{Planck} PR4 $+$ ACT DR6 harmonic fusion ($\kcmb$) & $+3 \pm 28$ & $28$ & $+2$ & $20.9/30$ ($0.890$) \\
Hartlap-scaled Gaussian likelihood on 500-sim covariance & $+1 \pm 30$ & $30$ & $0$ & $20.5/30$ ($0.904$) \\
Fixed-theory Knox covariance ($C_\ell^{\mathrm{th}} + \bar{N}_{\mathrm{shot}}$) & $-6 \pm 26$ & $26$ & $-7$ & $15.7/30$ ($0.985$) \\
Fix linear biases to high-$\ell$ prior means ($\sigma(b_{1,a}) = 0$) & $+3^{+28}_{-27}$ & $28$ & $+1$ & $20.8/30$ ($0.895$) \\
Raw uncleaned counts $\times\kpr$ & $+75^{+34}_{-31}$ & $32$ & $+74$ & $40.7/30$ ($0.092$) \\
Stellar and scanning GLM without ecliptic-latitude spline & $+4^{+31}_{-30}$ & $30$ & $+3$ & $25.8/30$ ($0.686$) \\
Subsampled $9.9\times 10^5$-star smoothed templates & $-7^{+29}_{-30}$ & $29$ & $-8$ & $31.7/30$ ($0.381$) \\
Stricter de-aliased \texttt{QSOC} quality cut ($\texttt{flags\_qsoc}\le 16$) & $+23^{+39}_{-40}$ & $40$ & $+21$ ($+0.8\sigma_{\mathrm{nest}}$) & $17.6/30$ ($0.964$) \\
Pure spectroscopic galaxy-tail priors ($f_{\mathrm{low}}^{\mathrm{spec}}$) & $+5 \pm 29$ & $29$ & $+4$ & $20.5/30$ ($0.903$) \\
Omit $z < 0.40$ galaxy tail ($f_{\mathrm{low}} \equiv 0$) & $+6^{+29}_{-28}$ & $28$ & $+5$ & $20.3/30$ ($0.908$) \\
Single high-$z$ core bias per quasar shell (no inter-bin split) & $+3^{+28}_{-29}$ & $29$ & $+2$ & $20.6/30$ ($0.901$) \\
Uncalibrated \textit{Gaia} prism $dn/dz$ (no spectroscopic reweighting) & $+7^{+29}_{-28}$ & $28$ & $+6$ & $20.8/30$ ($0.894$) \\
Approximate template-derived $G_{\mathrm{proxy}} \le 20.65$ quasar cut & $+14^{+32}_{-31}$ & $31$ & $+13$ & $22.6/30$ ($0.831$) \\
Stellar-mass-selected galaxy response ($p_{\mathrm{gal}} = 0.55$) & $-1 \pm 29$ & $29$ & $-2$ & $20.4/30$ ($0.905$) \\
Omit wide-angle Kaiser RSD projection & $+1^{+30}_{-29}$ & $30$ & $0$ & $20.4/30$ ($0.906$) \\
Omit cosmic magnification ($s_{\mathrm{mag}} \equiv 0.4$) & $-1 \pm 29$ & $29$ & $-2$ & $20.5/30$ ($0.902$) \\
\end{tabular}
\end{ruledtabular}
\par\vspace{2pt}\footnotesize\raggedright
\textit{Notes.} Shifts are relative to $\fnl=+1^{+29}_{-28}$ at $p=1$. The fixed-theory Knox covariance omits correlations between overlapping shells. Dropping the off-diagonal entries of the simulation covariance also lowers $\chi^2$ at $\fnl=0$, from 20.9 to 13.7.
\end{table*}

\subsection{Completeness model}
We fit $S_a=\exp(\gamma_{0,a}+\mathbf X_{\rm sys}\bm\gamma_a)$ on pixels with $W>0.05$ by damped Newton iteration, minimizing the negative Poisson log-likelihood with an $L_2$ penalty ($\lambda_2=8$)~\cite{WeaverdyckHuterer2021}.
We standardize all 58 columns of $\mathbf X_{\rm sys}$ to zero mean and unit variance on this footprint.
The model has three groups of predictors.
\begin{points}
\item Cubic splines describe $|\beta|$ with knots at $0^\circ$, $12^\circ$, $24^\circ$, $35^\circ$, $41^\circ$, $45^\circ$, $49^\circ$, $56^\circ$, $68^\circ$, $80^\circ$ and $90^\circ$.
We use seven knots for $|b|$ and six each for the base-10 logarithms of the transit count, visibility periods and total stellar density.
\item We include log faint-star density, color excess $E(G_{\rm BP}-G_{\rm RP})$ and its square, mean \texttt{ruwe} and the blended-transit fraction. Two interaction terms multiply color excess by log stellar density and log transit count by log visibility periods.
\item Ten large-angle terms include $\sin\beta$, $\sin b$ and the $m=1,2$ sine and cosine terms in Galactic and ecliptic longitude.
\end{points}

\subsection{Covariance and likelihood}
We deconvolve the measured PR4 lensing spectrum on its own mask, smooth it with $\sigma_\ell=1.4$ and draw $N_{\rm sim}=500$ Gaussian maps at $\nside=64$.
Cross-correlations with the fixed tracer maps capture the $C_\ell^{ac}C_\ell^{\kappa\kappa}$ contribution.
We add the correlated-signal term using the squared-mask kernel $\Xi_{\ell\ell'}(W^2)=M_{\ell\ell'}(W^2)/(2\ell'+1)$~\cite{Alonso2019NaMaster,GarciaGarcia2019NaMaster},
\begin{align}
&\mathrm{Cov}_{\mathrm{sim}}\!\left(\hat{C}_b^{a\kappa}, \hat{C}_{b'}^{c\kappa}\right) = \mathrm{Cov}_{s=1..500}\!\left(\hat{C}_b^{a\kappa_{\mathrm{sim}}^{(s)}}, \hat{C}_{b'}^{c\kappa_{\mathrm{sim}}^{(s)}}\right) \nonumber \\
&\quad + \sum_{\ell,\ell'} D_{b\ell} D_{b'\ell'} C_{(\ell\ell')}^{a\kappa,\mathrm{th}} C_{(\ell\ell')}^{c\kappa,\mathrm{th}} \Xi_{\ell\ell'}(W^2),
\label{eq:mc500_cov}
\end{align}
where $C_{(\ell\ell')}^{a\kappa,\rm th}=[C_\ell^{a\kappa,\rm th}(0)+C_{\ell'}^{a\kappa,\rm th}(0)]/2$.
Compared with the fixed-theory Knox covariance~\cite{Knox1995}, the median bandpower error increases by 8\% and the largest increase reaches a factor of 2.04 in \texttt{QSO-1}.

For goodness-of-fit statistics the Hartlap factor is $(N_{\rm sim}-N_{\rm data}-2)/(N_{\rm sim}-1)=0.936$~\cite{Hartlap2007}.
For parameter inference we use the Student-$t$ log-likelihood~\cite{SellentinHeavens2016},
\begin{equation}
\ln \mathcal{L}_{\mathrm{SH}}(\theta) = -\frac{N_{\mathrm{sim}}}{2} \ln\!\left[ 1 + \frac{\Delta\mathbf{C}(\theta)^{\mathsf{T}} \mathrm{Cov}_{\mathrm{sim}}^{-1} \Delta\mathbf{C}(\theta)}{N_{\mathrm{sim}} - 1} \right],
\label{eq:sellentin_heavens}
\end{equation}
where $\Delta\mathbf C=\hat{\mathbf C}-\mathbf C^{\rm th}(\theta)$.

We run 56 walkers for 9,000 steps and discard the first 1,000 per walker.
The 448,000 remaining draws span roughly 50 integrated autocorrelation times $\tau_{\rm int}$ per walker ($N_{\rm eff}=1,870$--2,860 effective independent samples).
A second seed changes the median by 0.45 ($0.016\sigma$), and individual model checks use 3,800--4,500 steps.

\textit{Independent integration.}
At fixed nuisance parameters $\eta$, the cross-spectrum prediction is linear in $\fnl$ plus a constant,
$\mathbf C^{\rm th}=\mathbf c_0(\eta)+\fnl\mathbf c_1(\eta)$.
We integrate the conditional Student-$t$ likelihood over $-260<\fnl<260$, retaining its relative normalization for each of $2^{15}$ scrambled Sobol draws from the truncated nuisance priors.
The median is $+1.34$ with a 68\% interval of $[-27.87,+30.84]$, within $0.011\sigma$ of the MCMC median.
Dropping the direct \texttt{QSO-1} cross-spectra while retaining its bias prior in the redshift mixing model gives $-3.3$ with interval $[-33.1,+26.8]$.
We use $2^{11}$ draws per mock.

\subsection{Mock skies and interval coverage}
\textit{Signal loss.}
The 320 transfer simulations use the shot-noise-subtracted \texttt{QSO-2} bandpowers, floored at $4\times10^{-6}\,{\rm sr}$ and smoothed with $\sigma_\ell=2$.
For each Gaussian field $g$, we draw Poisson counts with mean $S_{\rm QSO\text{-}2}\max[\bar N(1+g),0.05]$ and refit the GLM.

\textit{Parameter recovery.}
For each input $\fnl$ we draw six correlated tracer fields and a lensing field from a $7\times7$ spectral matrix at each multipole.
We add the smoothed nonnegative excess power to each tracer diagonal, use the empirical PR4 lensing power and clip negative eigenvalues to zero.
The Poisson mean is $S_a\max[\bar N_a(1+g_a),0.02]$.
We refit the GLM after each draw.
For 80 dust tests we first multiply the mean by the normalized modulation $\exp[-0.90\Delta E_{\rm SFD}-1.60(\Delta E_{\rm SFD})^2]$~\cite{SFD1998}.
These tests recover $-0.3\pm2.8$ at zero input.

\textit{Coverage.}
Using full-sky mean counts and a fixed observed covariance, 240 trials give $60.0\%$ and $88.3\%$ coverage for nominal 68\% and 95\% intervals.
We instead measure $\bar N_a$ over $W>0.05$ and $S_a>0.2$.
The mean counts per pixel are 18.2, 16.9, 10.4, 12.2, 10.2 and 5.2 in Table~\ref{tab:shells} order.

On 720 footprint-matched skies, a fixed observed covariance gives $62.6\%$ and $92.4\%$ coverage.
With per-sky covariances, $492$ and $677$ of the 720 intervals contain the input (Sec.~\ref{subsec:null_tests}).
The 68\% coverage rates at inputs $-50$, 0 and $+50$ are $65.8\%$, $72.5\%$ and $66.7\%$, respectively.
On a separate set of 400 zero-input skies, coverage changes from $66.5\%$ and $95.0\%$ to $67.2\%$ and $97.2\%$.

\subsection{Latitude tests}
We match latitude samples in redshift, magnitude and color.
We use redshift steps of 0.20 from 0.50, $G$ boundaries at 18, 19, 19.5, 20, 20.25 and 20.5, and $G_{\rm BP}-G_{\rm RP}$ boundaries at $-0.1$, 0.2, 0.45, 0.7, 1.0 and 1.4.
We recompute the weights for each of 600 bootstrap samples of occupied $\nside=4$ sky blocks.
Finer quantile cells and $\nside=8$ blocks change the retention differences by at most 0.03 percentage points.

With the observed covariances fixed, the two estimators in Fig.~\ref{fig:latitude_diagnostics}(b) have correlation $0.625$.
Their difference has mean $+3.6$ and standard deviation $31.5$.
Centering on the simulated mean changes the two-sided tail fraction from $11.0\%$ to $13.8\%$.
Recomputing the band covariances on each isotropic sky reduces the scatter to $18.1$.
Those skies lack the enhanced foreground power seen at low Galactic latitude.

\section{Changes to the analysis and stability of the final fit}
\label{app:ablations}

Table~\ref{tab:waterfall} starts with approximate magnitude cuts, $52''$ SDSS matching and smoothed templates from $9.9\times10^5$ stars. With these noisy templates, switching to the simulation covariance downweights contaminated modes and shifts $\fnl$ by $+78.9$.
Full-catalog templates and the revised reddening mask then shift it by $-46.8$ and $-20.2$. Once both are in place, the result is much less sensitive to the covariance choice (Table~\ref{tab:full_ablations}).

\section{Supplementary \textit{Euclid}, foreground and ARF diagnostics}
\label{app:v4_details}

\textit{Euclid morphology metrics (Sec.~\ref{subsec:euclid_dr1_test}).}
Across \texttt{QSO-1..4}, isolated \textit{Euclid} counterparts have median separations of $0.0086''$, $0.0069''$, $0.0069''$ and $0.0067''$, with extended counts of $630/10{,}723$ ($5.88\%$), $21/12{,}816$ ($0.16\%$), $53/10{,}974$ ($0.48\%$) and $5/5{,}454$ ($0.09\%$).
In the five matched spectroscopic \texttt{QSO-1} pairs, median $0.4''$--$1.5''$ PSF-subtracted VIS residual flux fractions are $33.3\%$ (extended) versus $12.5\%$ (compact).
Across 7,073 parent \texttt{QSO-1} candidates, extended-minus-compact cut retention is $-2.55 \pm 1.07$ percentage points (pp) at fixed VIS magnitude and $z_{\rm QSOC}$, $+0.94 \pm 1.36$~pp adding $\mathrm{VIS}-H$, and $+1.46 \pm 1.02$~pp in $(G, G_{\rm BP}-G_{\rm RP}, z_{\rm QSOC})$ ($-1.2\pm8.2$~pp across 740 DESI DR1 quasars at $0.8\leq z_{\rm spec}<1.1$).
Baseline \textit{Gaia} features give held-out $\mathrm{AUC}=0.848$ ($0.875$ adding \texttt{Specmod} and infrared), and predicted \texttt{Combmod} retention correlates with external cleaned \texttt{QSO-1} density at $r=-0.021\pm0.018$.

\textit{Foreground star and cross-only checks (Sec.~\ref{subsec:lvdb_crf4}).}
Within $0.5^\circ$ of Sculptor, Draco and Sextans, $223/249$ ($89.6\%$), $174/203$ ($85.7\%$) and $87/109$ ($79.8\%$) selected \texttt{QSO-1} sources have \texttt{Specmod} $P_{\rm star}>0.9$, with weighted proper motions $(\mu_{\alpha*},\mu_\delta)$ matching Ref.~\cite{PaceErkalLi2022}: $(+0.042,-0.165)$ vs.\ $(+0.044,-0.188)$ in Draco, $(+0.073,-0.137)$ vs.\ $(+0.100,-0.158)$ in Sculptor, and $(-0.352,+0.023)$ vs.\ $(-0.409,+0.037)\,{\rm mas\,yr^{-1}}$ in Sextans (nearby-system masking leaves \textit{Euclid} extendedness at $5.82\%$).
In units of $10^{-6}\,{\rm sr}$ across $\ell\in\{[16,25),[25,38),[38,56)\}$, \texttt{QSO-1} auto-powers are $(27.46, 10.84, 12.78)$ originally, $(14.56, 4.55, 4.43)$ with the $1.5^\circ$ Local Volume mask ($1^\circ/2^\circ$ means $8.17/7.83$; 179 longitude shifts $12.75$--$18.85$, mean $16.85$; 12-bandpower $\chi^2$: $104.9\rightarrow20.2$ over $16\leq\ell<56$ and $9.5$, $p=0.663$ over $25\leq\ell<74$), $(15.72, 4.18, 5.54)$ with \texttt{gaia\_crf\_source} ($25\leq\ell<74$ $\chi^2=12.3$, $p=0.422$, rejecting $93.6$--$95.4\%$ of Sculptor/Draco/Sextans/M33 hotspots), and $(14.91, 4.07, 4.73)$ combined (mean $7.90$), vs.\ $\fnl=0$ predictions $(4.38, 4.52, 4.01)$ [and $(4.70, 4.43, 3.43)$ vs.\ $(4.57, 4.09, 3.35)$ across $[25,38),[38,56),[56,74)$ after six-shell masked recalibration].
At $4\leq\ell<10$, masked cross-shell power rises from $33.0$ ($G\leq20$) to $68.3$ ($20<G\leq20.65$).
Rebuilt 500-simulation covariances keep cross-only $\fnl$ at $+0.1$ (\texttt{gaia\_crf\_source}), $+8.4$ ($1.5^\circ$ mask; $-1.1/+13.5$ for $1^\circ/2^\circ$), and $+7.2$ (combined) vs.\ $+1.4$ baseline ($\sigma\simeq29$).

\textit{ARF goodness-of-fit and baseline scaling (Sec.~\ref{subsec:arf_forecasts}).}
Over $4\leq\ell<56$, $\fnl=0$ ARF auto-spectra give $\chi^2/{\rm dof}=6.57/5$ ($p=0.255$) for \texttt{QSO-1}, $15.02/15$ ($p=0.450$) for narrow \texttt{QSO-2..4}, and $8.43/5$ ($p=0.134$) for \texttt{CleanWide}, with \texttt{QSO-2..4}$\times$\texttt{CleanWide} $C_\ell^{gZ}$ ($16\leq\ell<56$) at $14.13/9$ ($p=0.118$).
Across \texttt{CleanWide}'s $2.2\,h^{-1}{\rm Gpc}$ baseline, $b_\phi(z)/D(z)$ rises nearly threefold, tightening narrow-shell ARF ($\fnl=+20\pm23$, $\sigma=23$ without $C_\ell^{gg}$) to $\chi^2/{\rm dof}=57.5/61$ ($p=0.603$; $+9\pm22$ for $\ell_{\min}^{ZZ}=10$), and $70.5/79$ ($p=0.743$) adding \texttt{QSO-2..4} $C_\ell^{gg}$.

\bibliographystyle{apsrev4-2}
\bibliography{references}

@article{Maldacena2003,
  author  = {Maldacena, Juan Martin},
  title   = {Non-Gaussian features of primordial fluctuations in single field inflationary models},
  journal = {J. High Energy Phys.},
  volume  = {2003},
  number  = {05},
  pages   = {013},
  year    = {2003},
  eprint  = {astro-ph/0210603},
  archivePrefix = {arXiv}
}

@article{CreminelliZaldarriaga2004,
  author  = {Creminelli, Paolo and Zaldarriaga, Matias},
  title   = {Single field consistency relation for the 3-point function},
  journal = {J. Cosmol. Astropart. Phys.},
  volume  = {2004},
  number  = {10},
  pages   = {006},
  year    = {2004},
  eprint  = {astro-ph/0407059},
  archivePrefix = {arXiv}
}

@article{Dalal2008,
  author  = {Dalal, Neal and Dor{\'e}, Olivier and Huterer, Dragan and Shirokov, Alexander},
  title   = {Imprints of primordial non-Gaussianities on large-scale structure: Scale-dependent bias and abundance of virialized objects},
  journal = {Phys. Rev. D},
  volume  = {77},
  pages   = {123514},
  year    = {2008},
  doi     = {10.1103/PhysRevD.77.123514},
  eprint  = {0710.4560},
  archivePrefix = {arXiv}
}

@article{MatarreseVerde2008,
  author  = {Matarrese, Sabino and Verde, Licia},
  title   = {The Effect of Primordial Non-Gaussianity on Halo Bias},
  journal = {Astrophys. J. Lett.},
  volume  = {677},
  pages   = {L77--L80},
  year    = {2008},
  doi     = {10.1086/587840},
  eprint  = {0801.4826},
  archivePrefix = {arXiv}
}

@article{Slosar2008,
  author  = {Slosar, An{\v{z}}e and Hirata, Christopher and Seljak, Uro{\v{s}} and Ho, Shirley and Padmanabhan, Nikhil},
  title   = {Constraints on local primordial non-Gaussianity from large scale structure},
  journal = {J. Cosmol. Astropart. Phys.},
  volume  = {2008},
  number  = {08},
  pages   = {031},
  year    = {2008},
  eprint  = {0805.3580},
  archivePrefix = {arXiv}
}

@article{Seljak2009,
  author  = {Seljak, Uro{\v{s}}},
  title   = {Extracting Primordial Non-Gaussianity without Cosmic Variance},
  journal = {Phys. Rev. Lett.},
  volume  = {102},
  pages   = {021302},
  year    = {2009},
  doi     = {10.1103/PhysRevLett.102.021302},
  eprint  = {0807.1770},
  archivePrefix = {arXiv}
}

@article{SchmittfullSeljak2018,
  author  = {Schmittfull, Marcel and Seljak, Uro{\v{s}}},
  title   = {Parameter constraints from cross-correlation of {CMB} lensing with galaxy clustering},
  journal = {Phys. Rev. D},
  volume  = {97},
  pages   = {123540},
  year    = {2018},
  doi     = {10.1103/PhysRevD.97.123540},
  eprint  = {1710.09465},
  archivePrefix = {arXiv}
}

@article{Planck2018PNG,
  author  = {{Planck Collaboration} and Akrami, Y. and others},
  title   = {{Planck} 2018 results. {IX}. {C}onstraints on primordial non-Gaussianity},
  journal = {Astron. Astrophys.},
  volume  = {641},
  pages   = {A9},
  year    = {2020},
  doi     = {10.1051/0004-6361/201935891},
  eprint  = {1905.05697},
  archivePrefix = {arXiv}
}

@article{Carron2022PR4,
  author  = {Carron, Julien and Mirmelstein, Mark and Lewis, Antony},
  title   = {{CMB} lensing from {Planck} {PR4} maps},
  journal = {J. Cosmol. Astropart. Phys.},
  volume  = {2022},
  number  = {09},
  pages   = {039},
  year    = {2022},
  doi     = {10.1088/1475-7516/2022/09/039},
  eprint  = {2206.07773},
  archivePrefix = {arXiv}
}

@article{Madhavacheril2024ACT,
  author  = {Madhavacheril, Mathew S. and Qu, Frank J. and Sherwin, Blake D. and MacCrann, Niall and Li, Yaqiong and others},
  title   = {The {Atacama Cosmology Telescope}: {DR6} Gravitational Lensing Map and Cosmological Parameters},
  journal = {Astrophys. J.},
  volume  = {962},
  pages   = {113},
  year    = {2024},
  doi     = {10.3847/1538-4357/acff5f},
  eprint  = {2304.05203},
  archivePrefix = {arXiv}
}

@article{Qu2024ACT,
  author  = {Qu, Frank J. and Sherwin, Blake D. and Madhavacheril, Mathew S. and Han, Dongwon and Crowley, Kevin T. and others},
  title   = {The {Atacama Cosmology Telescope}: A Measurement of the {DR6} {CMB} Lensing Power Spectrum and Its Implications for Structure Growth},
  journal = {Astrophys. J.},
  volume  = {962},
  pages   = {112},
  year    = {2024},
  doi     = {10.3847/1538-4357/acfe06},
  eprint  = {2304.05202},
  archivePrefix = {arXiv}
}

@article{StoreyFisher2024Quaia,
  author  = {Storey-Fisher, Kate and Hogg, David W. and Rix, Hans-Walter and Eilers, Anna-Christina and Fabbian, Giulio and Blanton, Michael R. and Alonso, David},
  title   = {Quaia, the {Gaia}--{unWISE} Quasar Catalog: An All-sky Spectroscopic Quasar Sample},
  journal = {Astrophys. J.},
  volume  = {964},
  pages   = {69},
  year    = {2024},
  doi     = {10.3847/1538-4357/ad1328},
  eprint  = {2306.17749},
  archivePrefix = {arXiv}
}

@article{Fabbian2026QuaiaPNG,
  author  = {Fabbian, Giulio and Alonso, David and Storey-Fisher, Kate and Cornish, Thomas},
  title   = {Constraints on primordial non-Gaussianity from {Quaia}},
  journal = {J. Cosmol. Astropart. Phys.},
  volume  = {2026},
  number  = {02},
  pages   = {056},
  year    = {2026},
  doi     = {10.1088/1475-7516/2026/02/056},
  eprint  = {2504.20992},
  archivePrefix = {arXiv}
}

@article{Chaussidon2025DESI,
  author  = {Chaussidon, Edmond and Y{\`e}che, Christophe and de Mattia, Arnaud and others},
  title   = {Constraining primordial non-Gaussianity with {DESI} 2024 {LRG} and {QSO} samples},
  journal = {J. Cosmol. Astropart. Phys.},
  volume  = {2025},
  number  = {06},
  pages   = {029},
  year    = {2025},
  eprint  = {2411.17623},
  archivePrefix = {arXiv}
}

@article{Mueller2022eBOSS,
  author  = {Mueller, Eva-Maria and Rezaie, Mehdi and Percival, Will J. and Ross, Ashley J. and Ruggeri, Rossana and Seo, Hee-Jong and others},
  title   = {The clustering of galaxies in the completed {SDSS-IV} extended {Baryon Oscillation Spectroscopic Survey}: Primordial non-Gaussianity in {F}ourier space},
  journal = {Mon. Not. R. Astron. Soc.},
  volume  = {514},
  pages   = {3396--3409},
  year    = {2022},
  doi     = {10.1093/mnras/stac812},
  eprint  = {2106.13725},
  archivePrefix = {arXiv}
}

@article{Rezaie2021eBOSS,
  author  = {Rezaie, Mehdi and Ross, Ashley J. and Seo, Hee-Jong and Mueller, Eva-Maria and Percival, Will J. and others},
  title   = {Primordial non-Gaussianity from the completed {SDSS-IV} extended {Baryon Oscillation Spectroscopic Survey} -- {I}: Catalogue preparation and systematic mitigation},
  journal = {Mon. Not. R. Astron. Soc.},
  volume  = {506},
  pages   = {3439--3454},
  year    = {2021},
  doi     = {10.1093/mnras/stab1730},
  eprint  = {2106.13724},
  archivePrefix = {arXiv}
}

@article{Castorina2019,
  author  = {Castorina, Emanuele and Hand, Nick and Seljak, Uro{\v{s}} and Beutler, Florian and Chuang, Chia-Hsun and others},
  title   = {Redshift-weighted constraints on primordial non-Gaussianity from the clustering of the {eBOSS} {DR14} quasars in {F}ourier space},
  journal = {J. Cosmol. Astropart. Phys.},
  volume  = {2019},
  number  = {09},
  pages   = {010},
  year    = {2019},
  doi     = {10.1088/1475-7516/2019/09/010},
  eprint  = {1904.08859},
  archivePrefix = {arXiv}
}

@article{Barreira2020,
  author  = {Barreira, Alexandre},
  title   = {On the impact of galaxy bias uncertainties on primordial non-Gaussianity constraints},
  journal = {J. Cosmol. Astropart. Phys.},
  volume  = {2020},
  number  = {12},
  pages   = {031},
  year    = {2020},
  doi     = {10.1088/1475-7516/2020/12/031},
  eprint  = {2009.06622},
  archivePrefix = {arXiv}
}

@article{Hivon2002MASTER,
  author  = {Hivon, Eric and G{\'o}rski, Krzysztof M. and Netterfield, C. Barth and Crill, Brendan P. and Prunet, Simon and Hansen, Frode K.},
  title   = {{MASTER} of the Cosmic Microwave Background Anisotropy Power Spectrum: A Fast Method for Statistical Analysis of Large and Complex Cosmic Microwave Background Data Sets},
  journal = {Astrophys. J.},
  volume  = {567},
  pages   = {2--17},
  year    = {2002},
  doi     = {10.1086/338126},
  eprint  = {astro-ph/0105302},
  archivePrefix = {arXiv}
}

@article{Abdurrouf2022SDSSDR17,
  author  = {{Abdurro'uf} and Accetta, Katherine and Aerts, Conny and Silva Aguirre, V{\'\i}ctor and Ahumada, Romina and others},
  title   = {The Seventeenth Data Release of the {Sloan Digital Sky Surveys}: Complete Release of {MaNGA}, {MaStar}, and {APOGEE-2} Data},
  journal = {Astrophys. J. Suppl. Ser.},
  volume  = {259},
  pages   = {35},
  year    = {2022},
  doi     = {10.3847/1538-4365/ac4414},
  eprint  = {2112.02026},
  archivePrefix = {arXiv}
}

@article{EisensteinHu1998,
  author  = {Eisenstein, Daniel J. and Hu, Wayne},
  title   = {Baryonic Features in the Matter Transfer Function},
  journal = {Astrophys. J.},
  volume  = {496},
  pages   = {605--614},
  year    = {1998},
  doi     = {10.1086/305424},
  eprint  = {astro-ph/9709112},
  archivePrefix = {arXiv}
}

@article{Kaiser1987,
  author  = {Kaiser, Nick},
  title   = {Clustering in real space and in redshift space},
  journal = {Mon. Not. R. Astron. Soc.},
  volume  = {227},
  pages   = {1--21},
  year    = {1987},
  doi     = {10.1093/mnras/227.1.1}
}

@article{ForemanMackey2013emcee,
  author  = {Foreman-Mackey, Daniel and Hogg, David W. and Lang, Dustin and Goodman, Jonathan},
  title   = {\texttt{emcee}: The {MCMC} Hammer},
  journal = {Publ. Astron. Soc. Pac.},
  volume  = {125},
  pages   = {306--312},
  year    = {2013},
  doi     = {10.1086/670067},
  eprint  = {1202.3665},
  archivePrefix = {arXiv}
}

@article{Gorski2005HEALPix,
  author  = {G{\'o}rski, K. M. and Hivon, E. and Banday, A. J. and Wandelt, B. D. and Hansen, F. K. and Reinecke, M. and Bartelmann, M.},
  title   = {{HEALPix}: A Framework for High-Resolution Discretization and Fast Analysis of Data Distributed on the Sphere},
  journal = {Astrophys. J.},
  volume  = {622},
  pages   = {759--771},
  year    = {2005},
  doi     = {10.1086/427976},
  eprint  = {astro-ph/0409513},
  archivePrefix = {arXiv}
}

@misc{GaiaDR4Summary2026,
  author        = {{Gaia Collaboration} and Brown, A. G. A. and Vallenari, A. and Sahlmann, J. and others},
  title         = {{Gaia} Data Release 4. {C}ontent and {P}roperties},
  year          = {2026},
  eprint        = {2612.06191},
  archivePrefix = {arXiv},
  primaryClass  = {astro-ph.GA}
}

@article{Planck2018Cosmo,
  author  = {{Planck Collaboration} and Aghanim, N. and others},
  title   = {{Planck} 2018 results. {VI}. {C}osmological parameters},
  journal = {Astron. Astrophys.},
  volume  = {641},
  pages   = {A6},
  year    = {2020},
  doi     = {10.1051/0004-6361/201833910},
  eprint  = {1807.06209},
  archivePrefix = {arXiv}
}

@article{Newman2008,
  author  = {Newman, Jeffrey A.},
  title   = {Calibrating Redshift Distributions Beyond Spectroscopic Limits with Cross-Correlations},
  journal = {Astrophys. J.},
  volume  = {684},
  pages   = {88--104},
  year    = {2008},
  doi     = {10.1086/589982},
  eprint  = {0805.1409},
  archivePrefix = {arXiv}
}

@article{Carron2013Cov,
  author  = {Carron, Julien},
  title   = {On the assumption of {G}aussianity for cosmological two-point statistics and parameter dependent covariance matrices},
  journal = {Astron. Astrophys.},
  volume  = {551},
  pages   = {A88},
  year    = {2013},
  doi     = {10.1051/0004-6361/201220538},
  eprint  = {1204.4724},
  archivePrefix = {arXiv}
}

@article{GaiaDR3Extragalactic2023,
  author  = {{Gaia Collaboration} and Bailer-Jones, C. A. L. and Teyssier, D. and Delchambre, L. and Ducourant, C. and others},
  title   = {{Gaia} Data Release 3: The extragalactic content},
  journal = {Astron. Astrophys.},
  volume  = {674},
  pages   = {A41},
  year    = {2023},
  doi     = {10.1051/0004-6361/202243232},
  eprint  = {2206.05681},
  archivePrefix = {arXiv}
}

@article{Krolewski2024DESIPNG,
  author  = {Krolewski, Alex and Percival, Will J. and Ferraro, Simone and Chaussidon, Edmond and Rezaie, Mehdi and others},
  title   = {Constraining primordial non-Gaussianity from {DESI} quasar targets and {Planck} {CMB} lensing},
  journal = {J. Cosmol. Astropart. Phys.},
  volume  = {2024},
  number  = {03},
  pages   = {021},
  year    = {2024},
  doi     = {10.1088/1475-7516/2024/03/021},
  eprint  = {2305.07650},
  archivePrefix = {arXiv}
}

@article{BermejoCliment2025DESILRG,
  author  = {Bermejo-Climent, J. R. and Demina, R. and Krolewski, A. and Chaussidon, E. and Rezaie, M. and others},
  title   = {Constraints on primordial non-Gaussianity from the cross-correlation of {DESI} {Luminous Red Galaxies} and {Planck} {CMB} lensing},
  journal = {Astron. Astrophys.},
  volume  = {698},
  pages   = {A177},
  year    = {2025},
  doi     = {10.1051/0004-6361/202453425},
  eprint  = {2412.10279},
  archivePrefix = {arXiv}
}

@article{Krolewski2021unWISE,
  author  = {Krolewski, Alex and Ferraro, Simone and White, Martin},
  title   = {Cosmological constraints from {unWISE} and {Planck} {CMB} lensing tomography},
  journal = {J. Cosmol. Astropart. Phys.},
  volume  = {2021},
  number  = {12},
  pages   = {028},
  year    = {2021},
  doi     = {10.1088/1475-7516/2021/12/028},
  eprint  = {2105.03421},
  archivePrefix = {arXiv}
}

@article{SellentinHeavens2016,
  author  = {Sellentin, Elena and Heavens, Alan F.},
  title   = {Parameter inference with estimated covariance matrices},
  journal = {Mon. Not. R. Astron. Soc.},
  volume  = {456},
  pages   = {L132--L136},
  year    = {2016},
  doi     = {10.1093/mnrasl/slv190},
  eprint  = {1511.05969},
  archivePrefix = {arXiv}
}

@article{Hartlap2007,
  author  = {Hartlap, J. and Simon, P. and Schneider, P.},
  title   = {Why your model parameter confidences might be too optimistic. {U}nbiased estimation of the inverse covariance matrix},
  journal = {Astron. Astrophys.},
  volume  = {464},
  pages   = {399--404},
  year    = {2007},
  doi     = {10.1051/0004-6361:20066170},
  eprint  = {astro-ph/0608064},
  archivePrefix = {arXiv}
}

@article{GarciaGarcia2019NaMaster,
  author  = {Garc{\'\i}a-Garc{\'\i}a, Carlos and Alonso, David and Bellini, Emilio},
  title   = {Disconnected pseudo-{$C_\ell$} covariances for projected large-scale structure data},
  journal = {J. Cosmol. Astropart. Phys.},
  volume  = {2019},
  number  = {11},
  pages   = {043},
  year    = {2019},
  doi     = {10.1088/1475-7516/2019/11/043},
  eprint  = {1906.11765},
  archivePrefix = {arXiv}
}

@article{SFD1998,
  author  = {Schlegel, David J. and Finkbeiner, Douglas P. and Davis, Marc},
  title   = {Maps of Dust Infrared Emission for Use in Estimation of Reddening and Cosmic Microwave Background Radiation Foregrounds},
  journal = {Astrophys. J.},
  volume  = {500},
  pages   = {525--553},
  year    = {1998},
  doi     = {10.1086/305772},
  eprint  = {astro-ph/9710327},
  archivePrefix = {arXiv}
}

@article{DESIDR1_2025,
  author  = {{DESI Collaboration} and Abdul-Karim, M. and others},
  title   = {Data Release 1 of the {Dark Energy Spectroscopic Instrument}},
  journal = {Astron. J.},
  volume  = {171},
  pages   = {285},
  year    = {2026},
  eprint  = {2503.14745},
  archivePrefix = {arXiv}
}

@article{KomatsuSpergel2001,
  author  = {Komatsu, Eiichiro and Spergel, David N.},
  title   = {Acoustic signatures in the primary microwave background bispectrum},
  journal = {Phys. Rev. D},
  volume  = {63},
  pages   = {063002},
  year    = {2001},
  doi     = {10.1103/PhysRevD.63.063002},
  eprint  = {astro-ph/0005036},
  archivePrefix = {arXiv}
}

@article{Bartolo2004,
  author  = {Bartolo, Nicola and Komatsu, Eiichiro and Matarrese, Sabino and Riotto, Antonio},
  title   = {Non-Gaussianity from inflation: Theory and observations},
  journal = {Phys. Rept.},
  volume  = {402},
  pages   = {103--266},
  year    = {2004},
  doi     = {10.1016/j.physrep.2004.08.022},
  eprint  = {astro-ph/0406398},
  archivePrefix = {arXiv}
}

@article{Barreira2022,
  author  = {Barreira, Alexandre},
  title   = {Can we actually constrain {$f_{\mathrm{NL}}$} using the scale-dependent bias effect? {A}n illustration of the impact of galaxy bias uncertainties using the {BOSS} {DR12} galaxy power spectrum},
  journal = {J. Cosmol. Astropart. Phys.},
  volume  = {2022},
  number  = {11},
  pages   = {013},
  year    = {2022},
  doi     = {10.1088/1475-7516/2022/11/013},
  eprint  = {2205.05673},
  archivePrefix = {arXiv}
}

@article{Padmanabhan2007,
  author  = {Padmanabhan, Nikhil and Schlegel, David J. and Seljak, Uro{\v{s}} and Makarov, Alexey and Bahcall, Neta A. and others},
  title   = {The clustering of luminous red galaxies in the {Sloan Digital Sky Survey} imaging data},
  journal = {Mon. Not. R. Astron. Soc.},
  volume  = {378},
  pages   = {852--872},
  year    = {2007},
  doi     = {10.1111/j.1365-2966.2007.11593.x},
  eprint  = {astro-ph/0605302},
  archivePrefix = {arXiv}
}

@article{Hui2007Magnification,
  author  = {Hui, Lam and Gazta{\~n}aga, Enrique and LoVerde, Marilena},
  title   = {Anisotropic magnification distortion of the {3D} galaxy correlation. {I}. {R}eal space},
  journal = {Phys. Rev. D},
  volume  = {76},
  pages   = {103502},
  year    = {2007},
  doi     = {10.1103/PhysRevD.76.103502},
  eprint  = {0706.1071},
  archivePrefix = {arXiv}
}

@article{Delchambre2023Apsis,
  author  = {Delchambre, L. and Bailer-Jones, C. A. L. and Bellas-Velidis, I. and Drimmel, R. and Garabato, D. and others},
  title   = {{Gaia} Data Release 3: {A}psis {III} -- {N}on-stellar content and source classification},
  journal = {Astron. Astrophys.},
  volume  = {674},
  pages   = {A31},
  year    = {2023},
  doi     = {10.1051/0004-6361/202243423},
  eprint  = {2206.06710},
  archivePrefix = {arXiv}
}

@article{Chiarenza2026DESIQSOxPR4,
  author  = {Chiarenza, Sofia and Krolewski, Alex and Bonici, Marco and others},
  title   = {Constraining primordial non-Gaussianity from {DESI} {DR1} quasars and {Planck} {PR4} {CMB} Lensing},
  journal = {J. Cosmol. Astropart. Phys.},
  volume  = {2026},
  number  = {05},
  pages   = {098},
  year    = {2026},
  eprint  = {2512.17865},
  archivePrefix = {arXiv}
}

@misc{Menard2013,
  author        = {M{\'e}nard, Brice and Scranton, Ryan and Schmidt, Samuel and Morrison, Chris and Jeong, Donghui and Budav{\'a}ri, Tam{\'a}s and Rahman, Mubdi},
  title         = {Clustering-based redshift estimation: method and application to data},
  year          = {2013},
  eprint        = {1303.4722},
  archivePrefix = {arXiv},
  primaryClass  = {astro-ph.CO}
}

@article{Desjacques2018Bias,
  author  = {Desjacques, Vincent and Jeong, Donghui and Schmidt, Fabian},
  title   = {Large-scale galaxy bias},
  journal = {Phys. Rept.},
  volume  = {733},
  pages   = {1--193},
  year    = {2018},
  doi     = {10.1016/j.physrep.2017.12.002},
  eprint  = {1611.09787},
  archivePrefix = {arXiv}
}

@article{MunshiHeavens2010,
  author  = {Munshi, Dipak and Heavens, Alan},
  title   = {A new approach to probing primordial non-Gaussianity},
  journal = {Mon. Not. R. Astron. Soc.},
  volume  = {401},
  pages   = {2406--2418},
  year    = {2010},
  doi     = {10.1111/j.1365-2966.2009.15820.x},
  eprint  = {0904.4478},
  archivePrefix = {arXiv}
}

@article{Schmittfull2015Skew,
  author  = {Schmittfull, Marcel and Baldauf, Tobias and Seljak, Uro{\v{s}}},
  title   = {Near optimal bispectrum estimators for large-scale structure},
  journal = {Phys. Rev. D},
  volume  = {91},
  pages   = {043530},
  year    = {2015},
  doi     = {10.1103/PhysRevD.91.043530},
  eprint  = {1411.6595},
  archivePrefix = {arXiv}
}

@article{Alonso2019NaMaster,
  author  = {Alonso, David and Sanchez, Javier and Slosar, An{\v{z}}e and {LSST Dark Energy Science Collaboration}},
  title   = {A unified pseudo-{$C_\ell$} framework},
  journal = {Mon. Not. R. Astron. Soc.},
  volume  = {484},
  pages   = {4127--4151},
  year    = {2019},
  doi     = {10.1093/mnras/stz093},
  eprint  = {1809.09603},
  archivePrefix = {arXiv}
}

@article{Elsner2016ModeProjection,
  author  = {Elsner, Franz and Leistedt, Boris and Peiris, Hiranya V.},
  title   = {Unbiased pseudo-{$C_\ell$} power spectrum estimation with mode projection},
  journal = {Mon. Not. R. Astron. Soc.},
  volume  = {456},
  pages   = {2095--2104},
  year    = {2016},
  doi     = {10.1093/mnras/stv2777},
  eprint  = {1509.08933},
  archivePrefix = {arXiv}
}

@article{WeaverdyckHuterer2021,
  author  = {Weaverdyck, Noah and Huterer, Dragan},
  title   = {Mitigating contamination in {LSS} surveys: a comparison of methods},
  journal = {Mon. Not. R. Astron. Soc.},
  volume  = {503},
  pages   = {5061--5084},
  year    = {2021},
  doi     = {10.1093/mnras/stab709},
  eprint  = {2007.14499},
  archivePrefix = {arXiv}
}

@article{LoVerdeAfshordi2008,
  author  = {LoVerde, Marilena and Afshordi, Niayesh},
  title   = {Extended {L}imber approximation},
  journal = {Phys. Rev. D},
  volume  = {78},
  pages   = {123506},
  year    = {2008},
  doi     = {10.1103/PhysRevD.78.123506},
  eprint  = {0809.5112},
  archivePrefix = {arXiv}
}

@article{Fang2020NonLimber,
  author  = {Fang, Xiao and Krause, Elisabeth and Eifler, Tim and MacCrann, Niall},
  title   = {Beyond {L}imber: efficient computation of angular power spectra for galaxy clustering and weak lensing},
  journal = {J. Cosmol. Astropart. Phys.},
  volume  = {2020},
  number  = {05},
  pages   = {010},
  year    = {2020},
  doi     = {10.1088/1475-7516/2020/05/010},
  eprint  = {1911.11947},
  archivePrefix = {arXiv}
}

@article{EuclidMellier2025,
  author  = {{Euclid Collaboration} and Mellier, Y. and others},
  title   = {{Euclid}. {I}. {O}verview of the {Euclid} mission},
  journal = {Astron. Astrophys.},
  volume  = {697},
  pages   = {A1},
  year    = {2025},
  eprint  = {2405.13491},
  archivePrefix = {arXiv}
}

@article{SimonsObsAde2019,
  author  = {{Simons Observatory Collaboration} and Ade, Peter and Aguirre, James and Ahmed, Zeeshan and Aiola, Simone and Ali, Aamir and others},
  title   = {The {Simons Observatory}: science goals and forecasts},
  journal = {J. Cosmol. Astropart. Phys.},
  volume  = {2019},
  number  = {02},
  pages   = {056},
  year    = {2019},
  doi     = {10.1088/1475-7516/2019/02/056},
  eprint  = {1808.07445},
  archivePrefix = {arXiv}
}

@article{SimonsObsAbitbol2025,
  author  = {{Simons Observatory Collaboration} and Abitbol, M. and others},
  title   = {The {Simons Observatory}: Science Goals and Forecasts for the Enhanced Large Aperture Telescope},
  journal = {J. Cosmol. Astropart. Phys.},
  volume  = {2025},
  number  = {08},
  pages   = {034},
  year    = {2025},
  doi     = {10.1088/1475-7516/2025/08/034},
  eprint  = {2503.00636},
  archivePrefix = {arXiv}
}

@article{Schlafly2019unWISE,
  author  = {Schlafly, Edward F. and Meisner, Aaron M. and Green, Gregory M.},
  title   = {The {unWISE} Catalog: Two Billion Infrared Sources from Five Years of {WISE} Imaging},
  journal = {Astrophys. J. Suppl. Ser.},
  volume  = {240},
  pages   = {30},
  year    = {2019},
  doi     = {10.3847/1538-4365/aafbea},
  eprint  = {1901.03337},
  archivePrefix = {arXiv}
}

@article{Knox1995,
  author  = {Knox, Lloyd},
  title   = {Determination of inflationary observables by cosmic microwave background anisotropy experiments},
  journal = {Phys. Rev. D},
  volume  = {52},
  pages   = {4307--4318},
  year    = {1995},
  doi     = {10.1103/PhysRevD.52.4307},
  eprint  = {astro-ph/9504054},
  archivePrefix = {arXiv}
}

@misc{BermejoCliment2026QuaiaARF,
  author        = {Bermejo-Climent, Jos{\'e} Ram{\'o}n and Hern{\'a}ndez-Monteagudo, Carlos and Crespo-P{\'e}rez, Alba and Martin Camalich, Jorge and Alonso, David and Fabbian, Giulio and Storey-Fisher, Kate},
  title         = {Improving constraints on primordial non-Gaussianity from {Quaia} with a new cosmological observable: angular redshift fluctuations},
  year          = {2026},
  eprint        = {2601.16948},
  archivePrefix = {arXiv},
  primaryClass  = {astro-ph.CO}
}

@misc{RosadoMarin2026DESICross,
  author        = {Rosado-Mar{\'\i}n, A. J. and Ross, A. J. and Seo, H.-J. and others},
  title         = {Local primordial non-Gaussianity using cross-correlations of {DESI} tracers},
  year          = {2026},
  eprint        = {2604.05213},
  archivePrefix = {arXiv},
  primaryClass  = {astro-ph.CO}
}

@article{PaceErkalLi2022,
  author        = {Pace, Andrew B. and Erkal, Denis and Li, Ting S.},
  title         = {Proper Motions, Orbits, and Tidal Influences of {Milky Way} Dwarf Spheroidal Galaxies},
  journal       = {Astrophys. J.},
  volume        = {940},
  pages         = {136},
  year          = {2022},
  doi           = {10.3847/1538-4357/ac997b},
  eprint        = {2205.05699},
  archivePrefix = {arXiv},
  primaryClass  = {astro-ph.GA}
}

@misc{PaceLVDB2024,
  author        = {Pace, Andrew B.},
  title         = {The {Local Volume Database}: A Library of the Observed Properties of Nearby Dwarf Galaxies and Star Clusters},
  year          = {2024},
  doi           = {10.33232/001c.144859},
  eprint        = {2411.07424},
  archivePrefix = {arXiv},
  primaryClass  = {astro-ph.GA},
  note          = {Data release v1.1.3}
}

@article{HernandezMonteagudo2021ARF,
  author        = {Hern{\'a}ndez-Monteagudo, Carlos and Chaves-Montero, Jon{\'a}s and Angulo, Ra{\'u}l E.},
  title         = {Density weighted angular redshift fluctuations: a new cosmological observable},
  journal       = {Mon. Not. R. Astron. Soc. Lett.},
  volume        = {503},
  pages         = {L56--L61},
  year          = {2021},
  doi           = {10.1093/mnrasl/slaa172},
  eprint        = {1911.12056},
  archivePrefix = {arXiv},
  primaryClass  = {astro-ph.CO}
}

@article{GaiaCRF3Klioner2022,
  author        = {{Gaia Collaboration} and Klioner, S. A. and Lindegren, L. and Mignard, F. and Hern{\'a}ndez, J. and others},
  title         = {{Gaia} Early Data Release 3: The celestial reference frame ({Gaia-CRF3})},
  journal       = {Astron. Astrophys.},
  volume        = {667},
  pages         = {A148},
  year          = {2022},
  doi           = {10.1051/0004-6361/202243483},
  eprint        = {2204.12574},
  archivePrefix = {arXiv},
  primaryClass  = {astro-ph.GA}
}

@misc{EuclidDR1Expsup2026,
  author        = {{Euclid Collaboration}},
  title         = {{Euclid} Data Release 1 ({DR1-Foundation}) Explanatory Supplement},
  year          = {2026},
  howpublished  = {\url{https://euclid.esac.esa.int/dr/dr1/expsup/master.html}}
}

@article{BarreiraKrause2023,
  author  = {Barreira, Alexandre and Krause, Elisabeth},
  title   = {Towards optimal and robust {$f_{\rm NL}$} constraints with multi-tracer analyses},
  journal = {J. Cosmol. Astropart. Phys.},
  volume  = {2023},
  number  = {10},
  pages   = {044},
  year    = {2023},
  doi     = {10.1088/1475-7516/2023/10/044},
  eprint  = {2302.09066},
  archivePrefix = {arXiv}
}

@article{Sullivan2023,
  author  = {Sullivan, James M. and Prijon, Tijan and Seljak, Uro{\v{s}}},
  title   = {Learning to concentrate: multi-tracer forecasts on local primordial non-Gaussianity with machine-learned bias},
  journal = {J. Cosmol. Astropart. Phys.},
  volume  = {2023},
  number  = {08},
  pages   = {004},
  year    = {2023},
  doi     = {10.1088/1475-7516/2023/08/004},
  eprint  = {2303.08901},
  archivePrefix = {arXiv}
}

\end{document}